\documentclass[acmsmall]{acmart}
\AtBeginDocument{%
  }

\acmDOI{10.1145/3873958}

\usepackage{subcaption}

\usepackage{tabularx}
\usepackage{booktabs}
\usepackage{geometry}

\usepackage{longtable}
\usepackage{array}
\usepackage{multirow}
\usepackage{enumitem}
\usepackage{caption}

\begin{document}

\title{Decolonising Australian Computing Education: A Critical Political Economy Framework for Neoliberal Resistance and Indigenous Self-Determination}



\author{Jianhua Li}
\email{jack.li@deakin.edu.au}
\orcid{0000-0001-5878-6032}
\affiliation{%
  \institution{Deakin University}
  \city{Melbourne}
  \state{Victoria}
  \country{Australia}
}

\email{yin.paradies@deakin.edu.au}
\author{Yin Paradies}
\affiliation{%
  \institution{Deakin University}
  \city{Melbourne}
  \state{Victoria}
  \country{Australia}
}

\email{gang.li@deakin.edu.au}
\author{Gang Li}
\affiliation{%
  \institution{Deakin University}
  \city{Melbourne}
  \state{Victoria}
  \country{Australia}
}

\email{robin.doss@deakin.edu.au}
\author{Robin Doss}
\affiliation{%
  \institution{Deakin University}
  \city{Melbourne}
  \state{Victoria}
  \country{Australia}
}

\email{xiao.liu@deakin.edu.au}
\author{Xiao Liu}
\affiliation{%
  \institution{Deakin University}
  \city{Melbourne}
  \state{Victoria}
  \country{Australia}
}

\renewcommand{\shortauthors}{Li et al.}
\





\begin{abstract}
This study investigates the systemic exclusion of Indigenous Australians from computing fields, driven by colonial legacies and neoliberal policies that prioritise market-oriented education. Employing a critical political economy (CPE) framework, we explore the underrepresentation of First Peoples in Australia’s ICT education and industry, substantiated by an analysis of current Indigenous participation rates. Informed by Henry Giroux’s critical pedagogy, we develop a decolonisation strategy based on challenge, reframing, empowerment, and disruption. This approach is validAated through field studies, including handbook analysis, case studies, and an examination of the influences of First Nations ICT entrepreneurs, enabling Indigenous students to challenge neoliberal market logic, reclaim cultural heritage, and advance economic justice. We also conducted an online survey to evaluate ICT students’ readiness for curriculum transformation, finding that while students are receptive to decolonisation, they are not yet fully prepared for its adoption. By prioritising Indigenous voices and governance, guided by First Nations co-author, we propose strategies to decolonise ICT education that emphasise community values over profit-driven goals. This research contributes to CPE scholarship and provides practical recommendations for promoting equitable education.
\end{abstract}

\maketitle

\section{Introduction}
\label{sec:intro}

Australia is one of the most educated countries with 51.5\% of adults (25-64 years old) having earned a Bachelor's degree or above in 2022 \cite{galan2025share}. Unfortunately, only 8.1\% of Indigenous Australians had or were studying for a Bachelor’s degree in 2019 \cite{moskovska2024australia}. More concerningly, Indigenous Australians remain significantly underrepresented in the field of ICT, a disparity that persists despite the growing importance of digital literacy in the modern economy. According to the latest available data from 2021, only 241 commencing information technology students across Australia identified as Aboriginal and Torres Strait Islander \cite{herbert2024infusing}. Furthermore, the Australian Computer Society's Digital Pulse report highlights that less than 1\% of individuals in the technology workforce are First Nations peoples \cite{herbert2024infusing}. This underrepresentation is compounded by socioeconomic factors; Indigenous Australians face significant income disparities, with lower average incomes and higher rates of poverty, which further limit access to higher education and ICT careers \cite{aihw2023-bc, aph2007ChapterIndigenous}. Additionally, the geographic distribution of university campuses exacerbates these challenges; most ICT programs are offered in urban centres, making access to higher education for remote Indigenous communities even more difficult.

ICT is vital for First Nations people as it facilitates cultural preservation, education, career development, economic opportunity, and access to essential services, empowering them to participate fully in modern society and strengthen their communities. The historical oppression of Indigenous knowledge and education under colonial rule has laid the groundwork for contemporary inequities. Colonial policies comprehensively devalued Indigenous cultures and languages, restricting access to education and perpetuating cycles of disadvantage \cite{geyser2025decoloniality}. Nowadays, neoliberal approaches to education, which emphasise market-driven outcomes and individual responsibility, further entrench these disparities \cite{scott2011market}. ICT education, in particular, is often tailored to meet industry demands, prioritising technical skills over cultural relevance and social equity.

To address these challenges, this paper employs the frameworks of Critical Political Economy (CPE) and critical pedagogy. CPE provides a lens through which to analyse how economic and political structures, shaped by neoliberalism, influence educational practices and outcomes, often to the detriment of marginalised communities \cite{robertson2015towards}. Neoliberalism is a policy and ideological framework that emphasises free markets, privatisation, competition, and individual responsibility \cite{hart2024competition}. Critical pedagogy, as articulated by Henry Giroux, offers a vision of education as a site of resistance and transformation, where students and educators can challenge oppressive systems and work towards social justice \cite{giroux2024teachers}. By integrating these frameworks, we aim to propose a decolonised, Indigenous-led approach to ICT education that not only addresses the current underrepresentation but also fosters economic justice and cultural empowerment for First Nations communities. Such an approach would centre Indigenous knowledge and perspectives, ensuring that ICT education serves as a tool for self-determination and community development rather than merely reproducing existing power structures.

To guide this inquiry, we pose the following research questions:
\begin{enumerate} 
    \item How do colonial legacies and neoliberal policies intersect to shape the current landscape of ICT education  and reinforce the oppressing of Indigenous Australians?
    \item In what ways can decolonising ICT education interrupt the exclusion from a CPE perspective?
    \item What are the attitudes of current ICT students towards decolonising ICT curriculum?
    \item What is the role of Indigenous leadership in decolonising computing education?
    \item What recommendations are informed from CPE?
\end{enumerate}

\begin{figure}
    \centering
    \includegraphics[width=0.9\linewidth]{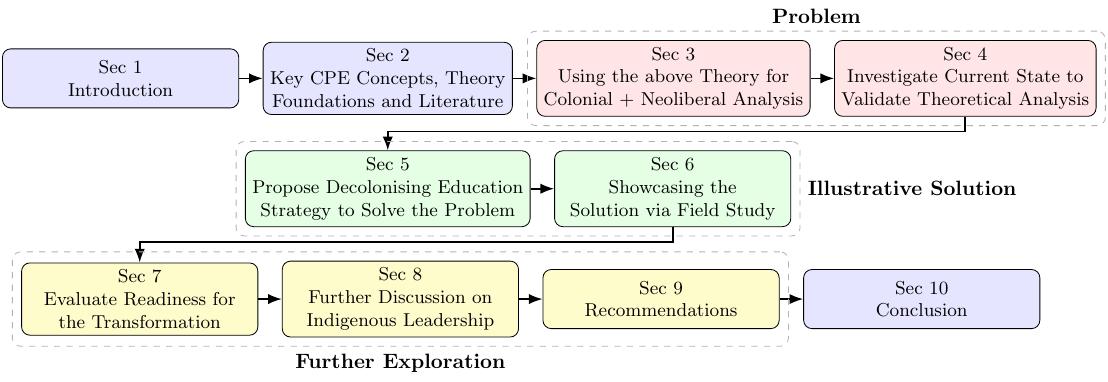}
    \caption{Structure of this Paper}
    \label{fig:paperstructure}
\end{figure}

Fig. \ref{fig:paperstructure} illustrates the flow of this paper. The remainder is structured as follows: Section \ref{sec:concepts} establishes the key concepts, theoretical foundations, and related work necessary to provide a robust framework for our analysis. Section \ref{sec:legacy} investigates a historical context, examining the impact of colonial and neoliberal influences on marginalised First Nations in a CPE lens. Section \ref{sec:current} presents the current state of Indigenous participation in ICT education, utilising enrolment, income, and geographic data. Section \ref{sec:strategy} outlines decolonisation strategies to interrupt the exclusion followed by field studies in Section \ref{sec:field_study} for illustrating how our strategies align with existing practice and Indigenous-led initiatives. Section \ref{sec:survey} explores readiness of current ICT students on curriculum decolonisation. Section \ref{sec:discussion} further discusses Indigenous leadership while Section \ref{sec:recommendation} presents recommendations informed by CPE. The paper concludes in Section \ref{sec:conclusion} with a summary of contributions and suggestions for future research.

\section{Key Concepts, Theoretical Foundations, and Related Work}
\label{sec:concepts}
\subsection{Key Concepts and Theoretical Foundations}
To contextualise our critical analysis of underrepresentation in ICT education and the call for its decolonisation, we outline several foundational concepts that inform our investigation. Note that professors with CPE backgrounds can skip this section.

\textbf{CPE} focuses on how structural forces, economic systems, political power, and historical conditions, shape institutional practices and social relations. In education, CPE helps reveal how access, curriculum, and participation are influenced by systemic inequality. Several CPE concepts are briefly explained below.

\textbf{Neoliberalism} refers to a policy framework privileging free-market logics, individualism, and competition. In the educational sphere, neoliberal reforms prioritise efficiency and employment outcomes, often sidelining equity, cultural relevance, and public good \cite{hart2024competition}. In the ICT sector, computing products and services are standardised and internationalised to enhance interoperability, reduce costs, and drive global market expansion. While these practices enable curriculum alignment with industry demands and bolster employability outcomes, they often marginalise local contexts and underrepresent diverse knowledge systems.

\begin{itemize}
   \item \textbf{Commodification}: The transformation of education into a market-driven commodity prioritising economic outcomes over cultural and social goals \cite{ball2007education, connolly2020computing}. Commodification is a central element of neoliberalism, as neoliberal ideology promotes the expansion of market principles and economic valuation into various spheres of life, including those previously considered public or outside the market. In Australia, this commodification has reshaped computing education into a neoliberal project, narrowing its focus to industry-relevant skills (e.g., programming) while neglecting Indigenous knowledges and pedagogies. Though superficially increasing access, such models often deepen educational inequities and constrain broader intellectual and social development.
    
   \item \textbf{Power Dynamics}: An integral part of neoliberalism, as it is a system that involves and is shaped by power relations, not just economic principles. ICT curriculum design is frequently dominated by non-Indigenous stakeholders, including institutional administrators and industry representatives, whose decision-making structures systematically exclude Indigenous voices and priorities \cite{robertson2015towards, meston2024re}. This imbalance perpetuates longstanding colonial legacies such as knowledge suppression, cultural erasure, and uneven resource allocation. When corporate or state actors dictate curriculum content, they risk reinforcing neocolonial labour pipelines that require Indigenous students either to assimilate into Western technology norms or disengage from systems that fail to recognise or respect their identities. These dynamics exacerbate disadvantage for marginalised learners and reproduce structural exclusions within educational institutions.
\end{itemize}

\textbf{Structural Inequality} is a consequence of neoliberalism. Persistent systemic barriers, including racism, socioeconomic disparities, and limited infrastructure, continue to restrict remote and regional Indigenous communities’ access to ICT education and employment opportunities \cite{aihw2023-ub, au2022unequal}. Most training programs and career pathways remain urban-centric, further isolating Indigenous learners. A notable lack of Indigenous role models in computing further compounds this issue, making it difficult for young people to envision viable futures in the discipline. As a result, Indigenous students and professionals remain critically underrepresented in ICT, reinforcing cycles of exclusion and missed opportunity.

\textbf{Colonialism and its Legacy} denote the enduring effects of settler colonial domination, which continue to marginalise Indigenous knowledge systems, perspectives, and aspirations. Colonialism and its legacy involve the historical and ongoing exploitation of Indigenous lands, resources, and cultures by colonial powers, often embedding systemic inequities. Neoliberalism extends colonial legacies by reinforcing inequitable resource distribution, commodifying education, and undermining epistemic justice. Educational institutions often reproduce these legacies by centring Eurocentric epistemologies. 

Colonialism and neoliberalism have entrenched systemic inequalities, particularly for Indigenous and rural communities, by fostering a \textbf{digital divide}, unequal access to digital infrastructure, education, and competencies \cite{gorski2005education}. This divide exacerbates socio-economic disparities and reinforces systemic disadvantage in technologically mediated societies, as market-driven policies and historical marginalisation limit resources and opportunities. Consequently, it fuels \textbf{social exclusion}, systematically marginalising individuals and communities from access to resources, decision-making, and opportunities \cite{bhalla1997social}. In computing education, this exclusion manifests in persistent underrepresentation of First Nations students, who face structural barriers, culturally irrelevant curricula, and limited access to industry connections, perpetuating a cycle of disadvantage driven by these intertwined historical and economic forces.

\textbf{Decolonisation of Education} entails dismantling colonial knowledge hierarchies, recognising Indigenous sovereignty, and embedding Indigenous perspectives and pedagogies into the curriculum \cite{geyser2025decoloniality}. It is a process of epistemic and institutional transformation.

These concepts provide the analytical tools to interrogate the intersection of technology, education, and social justice through a critical lens.

\subsection{Related Work: Decolonising Computing Education through Indigenous Epistemologies and Generative Justice}

A growing body of computing education research engages directly with Indigenous communities, epistemologies, and practices, moving beyond tokenistic inclusion toward structural decolonisation. Three interconnected traditions are particularly relevant to our Critical Political Economy (CPE) framework.

Ethnocomputing, pioneered by Eglash and colleagues, demonstrates how mathematically rich cultural heritage practices, such as African cornrow braiding patterns, Native American beadwork, or Mesoamerican calendar systems, can serve as legitimate and generative entry points into computer science education \cite{eglash2020race, lachney2021generative}. Rather than treating Indigenous knowledge as an ``add‑on'', ethnocomputing reveals the computational thinking already embedded in diverse cultural practices. Extending this, \textit{culturally sustaining‑revitalising computing} (CSCR) explicitly aims to sustain and revitalise Indigenous languages, knowledges, and community relationships through technology design \cite{bowdon2025culturally, ajani2024revitalizing}. Both approaches reject deficit narratives and foreground epistemic plurality.

Eglash’s concept of \textit{generative justice} provides a direct theoretical bridge to our CPE analysis. Generative justice argues that the benefits of computing should be distributed not only through neoliberal wage labour but also through local, artisanal, and community‑controlled economies. For example, automation can enhance, not replace, crafting professions when designed with and for Indigenous and African heritage communities \cite{eglash2016marx, eglash2020automation}. This directly challenges the commodification of education and technology that we critique in the Australian context. Generative justice reframes employability not as corporate pipeline but as community wealth building, resonating with our call for Indigenous self‑determination in ICT.

Race‑positive design operationalises these principles by turning cultural heritage into a generative asset for system design, avoiding the extractive tendencies of neoliberal ``diversity'' initiatives \cite{eglash2020race}. Lachney \textit{et al.} demonstrate this through African‑American cosmetology, where hair braiding algorithms become a basis for learning recursion and pattern generation, while simultaneously linking computing education to local entrepreneurial and community wealth \cite{lachney2021generative}. Sandoval (2024) introduces \textit{ancestral computing for sustainability}, re‑centring computing education on Indigenous mothering, relationality, and intergenerational care as a complement to ethnocomputing \cite{sandoval2024ancestral}. Such models align with our CRED strategies, particularly the reframing of curriculum through Indigenous epistemologies and the empowerment of community‑driven partnerships.

Extending these pedagogical and economic frameworks, Li  \textit{et al.} shift focus to the \textit{educator} as the primary site of decolonising work. Their paper introduces the \textbf{Decolonial Mindset Stack (DMS)}, a seven‑layer conceptual framework for computing educator transformation: \textit{Recognition, Reflection, Reframing, Reembedding, Reciprocity, Reclamation}, and \textit{Resurgence}. Grounded in Freirean critical pedagogy and Indigenous methodologies, the DMS aligns with relational lenses of ``About Me,'' ``Between Us,'' and ``By Us,'' fostering self‑reflexivity, relational accountability, and Indigenous sovereignty in computing education \cite{li2026developing}. Where ethnocomputing focuses on curriculum content and generative justice on economic structures, DMS addresses the professional formation of educators themselves, the necessary precondition for any sustainable decolonisation. Notably, the DMS framework shares significant common ground with our CRED model (Challenge, Reframe, Empower, Disrupt): both prioritise recognition of systemic exclusion, reflexivity as a transformative practice, and sustained commitment over one‑off interventions. Together, these complementary approaches suggest that decolonising ICT education requires simultaneous transformation at three levels: curriculum (ethnocomputing), educator identity (DMS), and economic governance (generative justice).

In Australia, the diversity of Indigenous communities, over 300 distinct language groups, varying from remote desert to urban settings, demands context‑specific approaches \cite{simpson2019language}. Our Section 4 data show stark disparities: only 241 commencing Indigenous ICT students nationally in 2021, a digital divide where 45.9\% of remote First Nations participants are highly excluded from digital access, and endemic underfunding of remote schools. These specific colonial and neoliberal entanglements differ from North American or African contexts, where reservations and post‑colonial nation‑states shape different dynamics.

Despite these challenges, forms of resistance and decolonisation are emerging. Indigenous‑led organisations such as Indigital (Mikaela Jade) deliver digital skills training embedded in storytelling and Caring for Country programs (see Table 5). The Yolŋu ``Teaching from Country'' project enables remote elders to co‑teach university courses using digital tools, centring Yolŋu epistemologies in academic settings. Queensland University of Technology’s Indigenous STEM initiatives (Section 6.2) provide an institutional case of growing Indigenous leadership. Li  \textit{et al.}  themselves are co‑authored by Indigenous scholars \cite{li2026developing}, embodying the co‑design and Indigenous leadership principles that our CRED framework advocates. However, as our handbook analysis reveals (Section 6.1), most Australian ICT curricula remain silent on Indigenous perspectives, and no full‑scale ethnocomputing or generative justice program has been systematically implemented in Australian computing degrees.

International ethnocomputing, generative justice, and decolonial mindset research provide powerful models, yet few studies explicitly centre a \textit{critical political economy of neoliberalism} within settler‑colonial Australia, nor do they embed Indigenous co‑governance of curriculum as a non‑negotiable prerequisite. Our paper builds on these foundations by (1) exposing how neoliberal funding, commodification, and urban‑centric resource allocation directly suppress Indigenous ICT participation, (2) proposing the CRED framework (Challenge, Reframe, Empower, Disrupt) that prioritises Indigenous leadership and governance at every level, (3) drawing on the DMS framework to reinforce the centrality of educator reflexivity, and (4) providing Australian empirical evidence (handbook analysis, survey, case studies, Indigenous entrepreneur narratives) that is currently scarce in the decolonising computing literature. Through this, we aim to translate generative justice principles and decolonial mindset practices into actionable, place‑based reforms for Australian ICT education.

\section{Colonial Legacies and Neoliberal Influences}
\label{sec:legacy}

Colonial classism evolved into contemporary funding disparities through neoliberal reforms, creating a persistent legacy of exclusion in Australian education. The Gonski Review, intended to redress inequities, was diluted to preserve subsidies for elite private schools, many rooted in colonial-era institutions serving affluent white families \cite{gonski2012review}. This entrenches digital divides: 24.7\% of Indigenous households lack internet access, compared to 14.2\% of non-Indigenous households, per the 2016 census as reported by Rennie and Thomas \cite{rennie2019aboriginal}. Ethnographies reveal remote Indigenous schools remain under-resourced in digital infrastructure, perpetuating cycles of low academic achievement of First Nations students \cite{ashw2023measure}. Underfunding fosters ‘digital deserts’ where outdated technology and resource scarcity lower completion rates, especially for disadvantaged students \cite{sahlberg2023better}. Glenn Fahey further reports that ‘[a]round 69 per cent of the student achievement gap is accounted for by differences in measurable student, school, and home factors’  \cite{fahey2021mind}, underscoring systemic barriers.

\begin{table}[ht!]
\centering
\caption{Colonial Legacies in Australian Educational Policies}
\footnotesize
\resizebox{\textwidth}{!}{
\begin{tabular}{p{2.5cm}p{4cm}p{6.5cm}}
\toprule
\textbf{Historical Policy} & \textbf{Colonial Logic} & \textbf{Contemporary Impact} \\
\midrule
Stolen Generations (1800s–1970s) & Forced removal of Indigenous children & Deficit narratives in teacher training; punitive attendance policies \\
White Australia Policy (1901–1973) & Racial exclusion and cultural assimilation & ICT infrastructure gaps in Indigenous communities; Eurocentric curricula \\
Neoliberal Reforms (1980s–present) & Market-driven resource stratification & Elite private schools hoard ICT funding; remote schools lack broadband \\
\bottomrule
\end{tabular}
}
\label{tab:colonial-mechanisms}
\end{table}

The historical marginalisation of Indigenous Australians in education, including ICT education, is deeply rooted in colonial policies that systematically excluded and oppressed First Nations peoples. The White Australia Policy, enacted in 1901 and persisting in various forms until the 1970s, was a cornerstone of this exclusion. Designed to restrict non-European immigration and promote a predominantly British cultural identity, the policy reinforced a societal framework that prioritised European values, languages, and knowledge systems over Indigenous ones \cite{koleth2010multiculturalism}. For Indigenous Australians, this translated into exclusion from mainstream education systems, with policies such as the forced removal of children from their families (known as the Stolen Generations) disrupting cultural continuity and access to education. Table~\ref{tab:colonial-mechanisms} presents more details about colonial legacies in Australian educational policies. These measures marginalised Indigenous communities, limiting their participation in formal education and perpetuating socioeconomic disparities that continue to impact access to fields like ICT.

Colonialism systematically devalued Indigenous knowledge systems, treating them as inferior to Western paradigms. In Australia, colonial authorities imposed Western educational models that ignored Indigenous languages, cultural practices, and traditional knowledge, often forcing Indigenous peoples to abandon their cultural heritage in favour of English and Western norms \cite{mundine2021reconciliation}. The erasure was particularly pronounced in science and technology education, where Indigenous contributions, such as sophisticated land management practices or cultural approaches to data stewardship, were overlooked. In the context of ICT education, the devaluation manifests as curricula that prioritise Western technological advancements while neglecting Indigenous perspectives, such as data sovereignty or culturally grounded technological innovation. This perpetuates colonial structures and fails to recognise the potential of Indigenous knowledge to contribute to sustainable and inclusive technological solutions.

Neoliberalism, which has shaped global education policy since the late 20th century, exacerbates these colonial inequities by transforming education into a market-driven enterprise \cite{giroux2024teachers}. In Australia, neoliberal policies emphasise employability, economic productivity, and alignment with industry needs, often at the expense of social equity and cultural inclusion \cite{rice2022navigating}. In ICT education, the emphasis on individual achievement \cite{li2025unlocking} and technical proficiency often overlooks Indigenous ways of learning, such as relational learning, which values community engagement and interconnectedness \cite{perrotta2020deep}. To clarify, computing curricula typically focus on solitary problem-solving and mastery of technical tools, disregarding the collaborative and relational aspects fundamental to First Nations epistemologies. This mismatch not only alienates Indigenous students but also limits the potential for culturally relevant and inclusive educational practices. Neoliberalism’s focus on privatisation and competition further limits access through funding cuts to public education and the rise of private institutions, disproportionately affecting Indigenous Australians who face higher poverty rates \cite{desierto2020impact}. The commodification of education, treating it as a product for market consumption rather than a public good, alienates Indigenous communities whose priorities often centre on cultural preservation and self-determination rather than market-driven outcomes.

The intersection of colonial legacies and neoliberal policies creates a double bind for Indigenous Australians in ICT education. Colonialism established a foundation of exclusion by devaluing Indigenous knowledge, while neoliberalism perpetuates these inequities by aligning education with market demands that often ignore Indigenous needs. For instance, ICT curricula focused on preparing students for multinational tech companies may neglect the unique challenges faced by Indigenous communities, such as bridging the digital divide in remote areas or developing technologies that respect Indigenous data sovereignty \cite{herbert2024infusing}. Addressing these challenges requires reimagining ICT education as a tool for Indigenous self-determination, with curricula co-designed with Indigenous communities to reflect their cultural and economic priorities, thereby disrupting both colonial and neoliberal structures.

\begin{figure}
    \centering
    \includegraphics[width=0.8\linewidth]{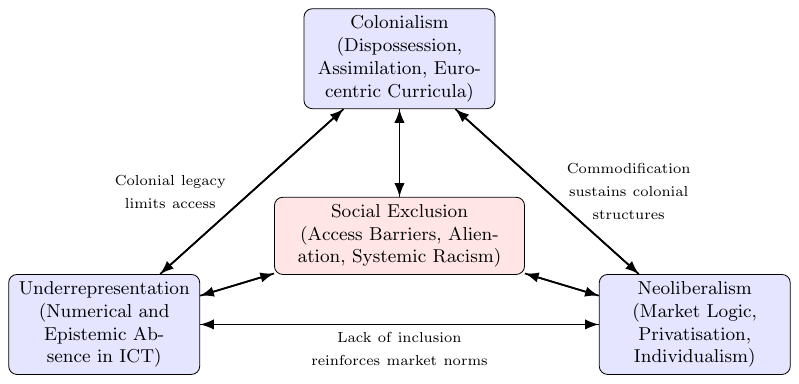}
    \caption{The Exclusion Triangle: A Dynamic Loop among Underrepresentation of ICT Education, Social Exclusion, and Colonialism \& Neoliberalism. Colonialism dispossessed Indigenous peoples of land, culture, and control over institutions, including education; Neoliberalism promotes market-based logics in education, competition, commodification, individualism; Persistent social exclusion produces enduring underrepresentation; Underrepresentation then feeds back into both colonial structures and neoliberal logics, allowing them to continue unchecked.}
    \label{fig:triangle}
\end{figure}

Fig. \ref{fig:triangle} reflects the above investigation in underrepresentation, social exclusion, colonialism and neoliberalism. It is a dynamic triangular feedback loop involving colonialism, neoliberalism, and underrepresentation. Colonialism generates exclusion, resulting in underrepresentation. Neoliberalism accelerates and legitimises this process through its funding models and policies. In turn, underrepresentation reinforces both colonial structures and neoliberal logics, allowing the cycle to persist unchecked. As we are transitioning to the digital era fuelled by computing technologies, the digital divide will be enlarged and more harmful in a broader domain. The above triangle has reshaped ICT education for many years, which can be verified through exploring the current state of Indigenous participation in Section \ref{sec:current}.

\section{Current State of Indigenous Participation in ICT Education}
\label{sec:current}

Indigenous Australians face significant underrepresentation in ICT education, reflecting deep-seated disparities in access and opportunity. While there was only 241 Indigenous enrolments in 2021, the number of commencing domestic students in IT rose to 21,917, suggesting that Indigenous students represent roughly 1.1\% of IT commencements \cite{education2023}. Assuming a typical three-year degree program, an estimated 1,500 Indigenous students are enrolled in IT programs, out of approximately 70,000 domestic IT students, constituting about 2.14\% of the IT student body. This is notably lower than the proportion of Indigenous Australians in the general population, which stands at 3.8\% \cite{abs2021}, highlighting a significant enrolment gap. It is worth noting that the retention rate of Indigenous students is usually much lower than average \cite{acses2025retention}, so the actual gap could be much larger than estimated above.

Economic disparities further exacerbate barriers to Indigenous participation in ICT education. In 2021, the median household income for Indigenous adults was \$825 per week, compared to \$1,141 for non-Indigenous adults, a \$316 weekly gap \cite{aihw2023-bc}. Wealth concentration exacerbates this divide, with the top 10\% of households holding 44\% of Australia’s wealth (averaging \$5.2 million per household), while the bottom 20\% hold just \$41,000 \cite{henry2024inequality}. This stratification limits low-income Indigenous students’ ability to afford tuition, technology, or extracurricular resources essential for ICT education. Furthermore, only 16\% of Indigenous adults in the lowest income quintile were employed, compared to 91\% in the highest, underscoring how financial instability prioritises survival over higher education \cite{aihw2023-bc}. This income disparity limits Indigenous students' ability to afford essential resources for ICT education, such as personal computers, software, and reliable internet access. Meanwhile, 40\% of Indigenous adults reported living in households that experienced days without money for basic living expenses in 2018--19, underscoring the financial constraints that hinder educational pursuits \cite{aihw2023-bc}.

\begin{figure*}[ht!]
    \centering
    \begin{subfigure}{0.48\textwidth}
        \centering
        \includegraphics[width=1.05\linewidth]{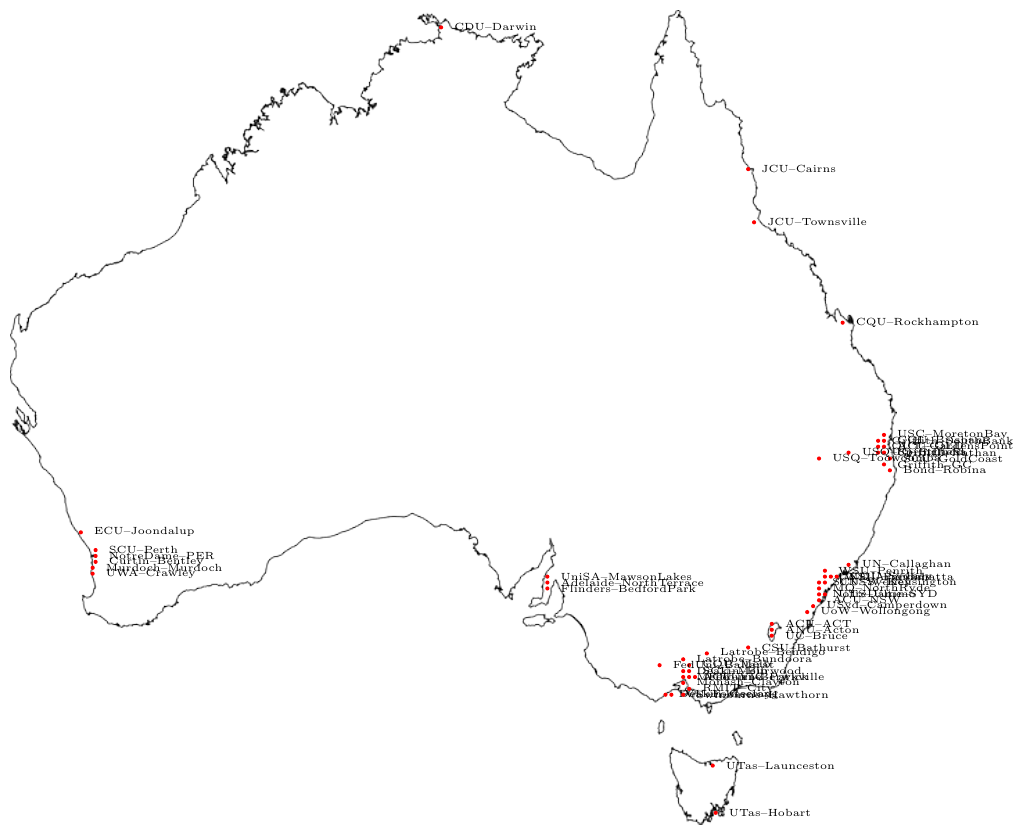}
        \caption{ICT Campus}
        \label{fig:first_subfigure}
    \end{subfigure}
    \begin{subfigure}{0.48\textwidth}
        \centering
        \includegraphics[width=0.95\linewidth]{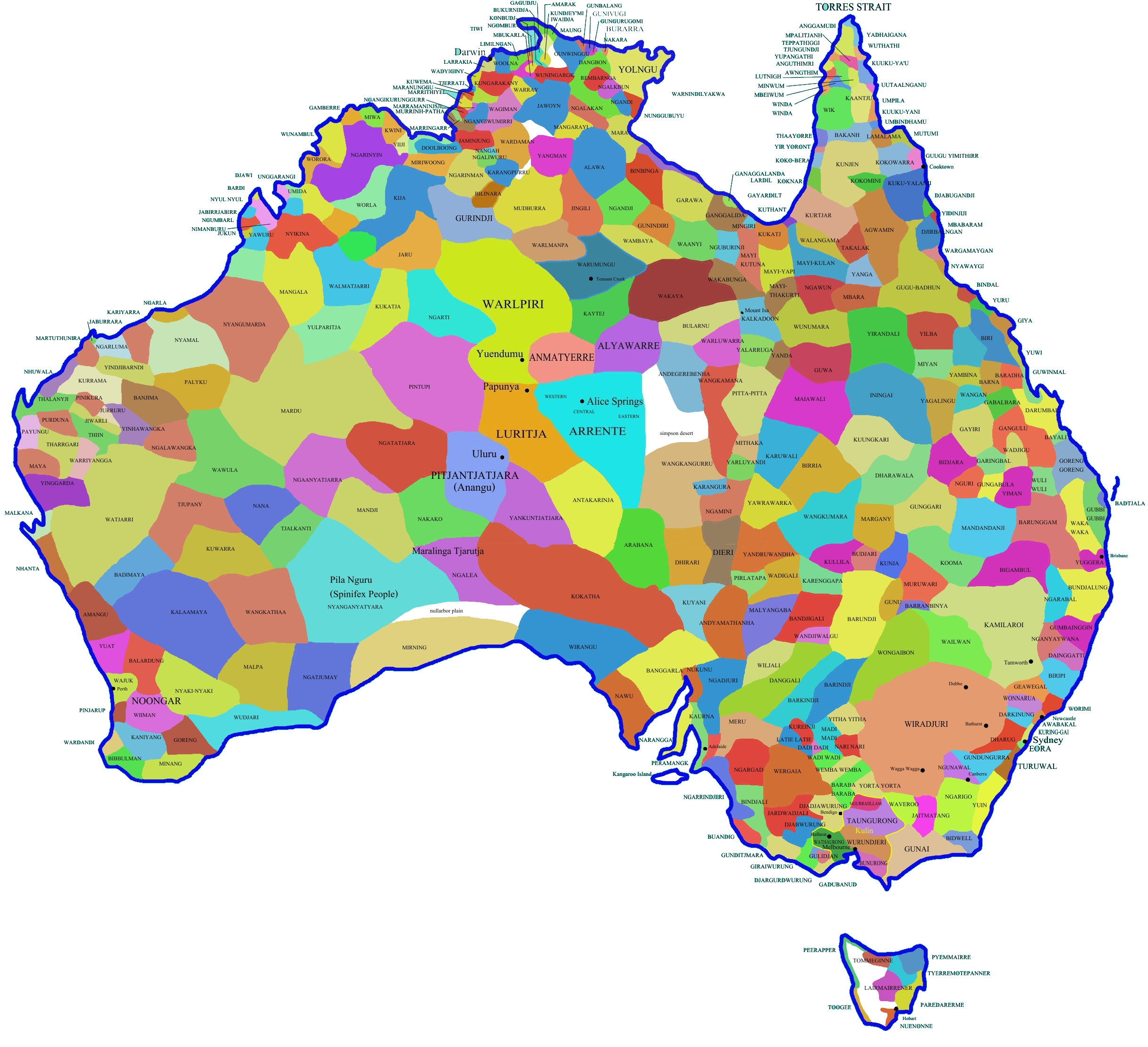}
        \caption{Indigenous Map (source: CAWA)}
        \label{fig:second_subfigure}
    \end{subfigure}
    \caption{Distribution of Computing Campus and First Nations Communities. This map generally depicts computing campuses in 2024, and larger groupings of First Peoples language, social, or nation groups, based on 1988-1994 publications. This map is indicative only and not suitable for native title or land claims.}
    \label{fig:campus}
\end{figure*}

Geographic barriers further significantly impede access to ICT education for Indigenous students.  Figure \ref{fig:campus} illustrates this disparity by comparing the locations of computing campuses and First Nations communities. For example, Sydney hosts more than ten campuses offering computing programs, while many Indigenous communities lack any nearby institutions. This urban bias, rooted in historical colonial infrastructure investments that prioritised non-Indigenous urban centres over Indigenous lands \cite{aph2007ChapterIndigenous}, forces Indigenous students to relocate, incurring substantial financial and cultural costs. In 2021, only 2.8\% of Indigenous adults in very remote regions were enrolled in education, compared to 14\% in major cities, underscoring stark disparities \cite{aihw2023-ub}. In 2022, approximately 2.3 million people were enrolled in study in major cities, compared to only 28,600 in remote or very remote areas \cite{statista2022enrolment}. On the other hand, prejudice and racism can discourage First Nations students from pursuing studies in computing and other STEM fields \cite{lee2022using, coombs2025first}. Teachers or counsellors may hold low expectations for First Nations students' academic abilities, leading to reduced support and encouragement in pursuing challenging subjects like computing. The limited representation of First Nations people in STEM fields can foster a sense that they neither belong nor have the potential to succeed in these areas \cite{kerrin2018toxicity}.

The emphasis on industry-aligned curricula, designed to meet the demands of urban-based tech industries, often overlooks the cultural and practical needs of Indigenous students, such as incorporating Indigenous knowledge systems or addressing community-specific technological challenges. Educational materials and curriculum may not be culturally relevant or inclusive, leading First Nations students to feel alienated or excluded from the learning environment \cite{maniapoto2025incorporating}. Privatisation trends and increased reliance on student fees, driven by neoliberal reforms, further limit access for Indigenous students facing economic hardship. As an illustration, the shift towards market-driven education has led to higher costs for higher education, with the Higher Education Loan Program (HELP) debts averaging \$23,685 per student in 2021, a burden that disproportionately affects low-income Indigenous households \cite{ferguson2021updated}.

The digital divide significantly compounds these barriers, particularly for Indigenous students in remote areas. A 2023 RMIT University report found that 45.9\% of remote First Nations research participants were highly excluded from digital access, compared to only 9.4\% of the broader Australian population \cite{featherstone2023mapping}. This exclusion stems from limited internet infrastructure, high connectivity costs, and low digital literacy in remote communities, where 73\% of residents reported cutting back on essentials to afford internet access. The transition to online learning, accelerated by the COVID-19 pandemic, has further disadvantaged Indigenous students, who often lack the reliable internet access necessary for participating in ICT education. Neoliberal policies that prioritise cost-effective urban infrastructure over equitable digital access exacerbate this divide, leaving remote Indigenous communities without the technological resources needed to engage in modern education.

The interplay of low enrolment rates, income disparities, urban-centric campus distribution, and the digital divide creates a complex web of barriers for Indigenous Australians in ICT education. Neoliberal policies, by prioritising market-driven outcomes over equity, perpetuate these disparities, necessitating a shift towards decolonised, Indigenous-led educational approaches that address both economic and geographic challenges.

Coulthard’s critique of colonial-capitalist recognition \cite{coulthard2014red}, revealed how capitalism extended colonial exploitation, e.g., through labour pipelines that assimilated Indigenous students into Western norms. Decolonising ICT education must disrupt this by embedding Indigenous governance and resisting commodification, a focus expanded in Section \ref{sec:strategy}.

\section{Decolonising ICT Education: Interrupting the Exclusion Triangle}
\label{sec:strategy}

\subsection{Significance in Challenge, Reframing, Empowerment, and Disruption (CRED)}
The persistent underrepresentation of First Nations peoples in computing education is not merely a statistical anomaly but a manifestation of deeper systemic issues rooted in colonial legacies, neoliberal ideologies, and educational practices that often oppress Indigenous knowledge systems. Analysing this phenomenon through the lenses of CPE reveals the multifaceted nature of the challenges and underscores the imperative of decolonising ICT education. To this end, the decolonisation refers to dismantling the colonial and neoliberal frameworks that dominate how ICT is taught. It involves rethinking curricula, access, teaching methods, and institutional power to create an equitable, inclusive, and critical educational system that honours diverse knowledge systems and resists systemic inequalities.

\begin{figure}
    \centering
    \includegraphics[width=0.7\linewidth]{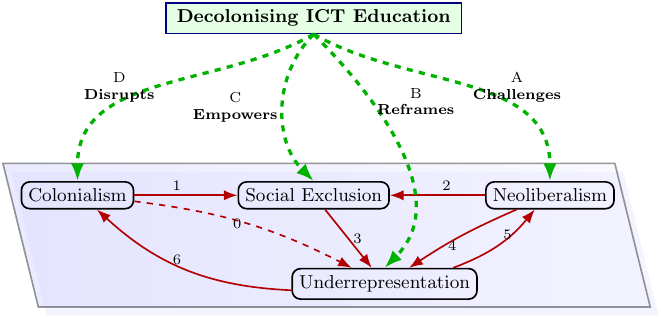}
    \caption{The Decolonisation Pyramid: Central Role of Decolonisation to Break the Exclusion Cycles. Red arrows depict systemic forces, colonialism and neoliberalism, that drive social exclusion and underrepresentation of Indigenous peoples in ICT. Green dashed arrows highlight how decolonising ICT education intervenes in these cycles by embedding Indigenous knowledges, challenging dominant paradigms, fostering culturally safe spaces, and enhancing Indigenous participation. Decolonisation acts as a transformative force that reframes education towards equity, justice, and relationality.}
    \label{fig:pyramid}
\end{figure}

Fig \ref{fig:pyramid} demonstrates the entangled systemic dynamics perpetuating the underrepresentation of Indigenous peoples in ICT education, foregrounding the role of decolonisation as a transformative intervention. Red arrows 0 through 6 delineate a recursive structure wherein colonialism (0, 1) and neoliberalism (2, 4) engender social exclusion (3), which in turn reinforces underrepresentation. This cyclical process is further entrenched as underrepresentation feeds back into neoliberal (5) and colonial (6) paradigms, sustaining epistemic marginalisation. Decolonising ICT education, represented by green arrows A–D, disrupts this cycle by challenging neoliberal logics (A), reframing underrepresentation through Indigenous epistemologies (B), empowering culturally inclusive participation (C), and dismantling colonial knowledge hierarchies (D). This decolonial praxis reorients ICT education towards justice, reciprocity, and social benefit, fostering epistemic plurality and inclusivity.

The underrepresentation of First Peoples in ICT education is not merely a matter of individual choices or abilities, often framed as a ``pipeline problem,'' but a structural issue deeply rooted in colonial histories, neoliberal logics of commodification, and unequal distributions of resources and power. This systemic exclusion leads to widening economic gaps, the loss of cultural sovereignty over digital spaces, and ongoing social marginalisation. Addressing these issues requires urgent redistributive and decolonising reforms, including rewriting curricula to centre Indigenous knowledge, reallocating funding to support equitable access, building community-controlled digital infrastructures, and embedding Indigenous leadership at all levels of ICT education and industry. Central to this transformation is the CRED process---challenge, reframing, empowerment, and disruption---which forms an integral part of the decolonisation pyramid to break the negative cycle. Next, we explore the road map for decolonising ICT education, outlining practical steps towards a more just and inclusive digital future.

\subsection{Implementation Strategy}
Decolonising ICT education requires a comprehensive, multilevel strategy to dismantle the colonial and neoliberal structures perpetuating Indigenous underrepresentation. Grounded in CPE and critical pedagogy, the following strategies address curriculum, staffing, access, policy, and partnerships to create an equitable and culturally relevant educational system. Table~\ref{tab:strategy} outlines these strategies, their actions, and expected outcomes, providing a road map for transformative change that empowers First Nations communities and promotes economic justice.

\begin{table}[htbp!]
\footnotesize
\centering
\caption{CRED Strategies for Decolonising ICT Education}
\renewcommand{\arraystretch}{1.2}
\begin{tabular}{>{\raggedright\arraybackslash}p{1.5cm} >{\raggedright\arraybackslash}p{8cm} >{\raggedright\arraybackslash}p{3cm}}
\toprule
\textbf{Level} & \textbf{Actions} & \textbf{Outcomes} \\
\midrule
\textbf{Access \& Support (Challenge)} &
\begin{itemize}[leftmargin=*, noitemsep]
  \item Fund scholarships, cadetships, and outreach programs targeting regional and remote Indigenous schools.
  \item Develop pre-tertiary ``bridging'' courses that integrate basic ICT skills with cultural context.
  \item Offer wrap-around support (cultural mentors, flexible delivery modes, community study hubs).
\end{itemize}
&
\begin{itemize}[leftmargin=*, noitemsep]
  \item Reduced entry barriers.
  \item Improved retention through culturally safe support networks.
\end{itemize}
\\
\midrule
\textbf{Curriculum \& Pedagogy (Reframe)} &
\begin{itemize}[leftmargin=*, noitemsep]
  \item Co-create content with Indigenous knowledge holders (Elders, communities).
  \item Embed Indigenous perspectives (story-based learning, connection to land, relational ethics) into core ICT subjects (coding, data science).
  \item Use yarning circles and on-country learning that address community priorities (e.g., cultural heritage preservation apps, bushfire early-warning systems).
\end{itemize}
&
\begin{itemize}[leftmargin=*, noitemsep]
  \item Learners see themselves reflected in course material.
  \item Knowledge validity expanded beyond Western paradigms.
\end{itemize}
\\
\midrule
\textbf{Staffing \& Leadership (Empower)} &
\begin{itemize}[leftmargin=*, noitemsep]
  \item Recruit and retain Indigenous academic staff and professional roles in ICT faculties.
  \item Provide cultural safety training and mentorship for non-Indigenous staff.
  \item Establish an Indigenous Advisory Council with real decision-making power over curricula, hiring, and partnerships.
\end{itemize}
&
\begin{itemize}[leftmargin=*, noitemsep]
  \item Institutional culture shifts towards shared governance.
  \item Staff development aligns with decolonial values.
\end{itemize}
\\
\textbf{Industry \& Community Partnerships (Empower)} &
\begin{itemize}[leftmargin=*, noitemsep]
  \item Co-design R\&D projects with Indigenous organisations (e.g., data sovereignty platforms, e-health solutions).
  \item Create paid internships and traineeships that combine ICT skills with cultural leadership.
  \item Build pipelines from community ICT centres into university and industry roles.
\end{itemize}
&
\begin{itemize}[leftmargin=*, noitemsep]
  \item Meaningful pathways from education to employment.
  \item Industry practices reshaped by Indigenous priorities.
\end{itemize}
\\
\midrule
\textbf{Policy \& Funding (Disrupt)} &
\begin{itemize}[leftmargin=*, noitemsep]
  \item Link public funding and accreditation to demonstrable Indigenous engagement and outcomes in ICT programs.
  \item Redirect a portion of corporate R\&D and industry-partnership funds into community-led ICT initiatives.
  \item Embed decolonial benchmarks into university strategic plans, with transparent reporting and accountability.
\end{itemize}
&
\begin{itemize}[leftmargin=*, noitemsep]
  \item Systemic incentives for long-term change.
  \item Resource flows aligned with equity and sovereignty goals.
\end{itemize}
\\
\bottomrule
\end{tabular}
\label{tab:strategy}
\end{table}

Critical pedagogy offers a transformative approach to counter neoliberalism’s impact on ICT education \cite{giroux2024teachers}. Viewing education as a practice of freedom, critical pedagogy encourages students to critically examine societal structures, challenge oppression, and envision equitable futures. In the context of decolonising ICT education, it empowers Indigenous students to integrate their cultural heritage into technological practices that foster both agency and self-determination. For instance, curricula could include projects where students develop technologies addressing Indigenous community needs, guided by Indigenous knowledge holders. Critical pedagogy also promotes inclusive classrooms that value diverse perspectives, encouraging dialogue on power, inequality, and resistance. By positioning educators as transformative intellectuals, it supports the creation of ICT programs that prioritise cultural empowerment and economic justice over market-driven outcomes.

These strategies collectively challenge the systemic barriers identified in the exclusion triangle (colonialism, neoliberalism, underrepresentation) investigated in Section \ref{sec:legacy}. By co-creating curricula with Indigenous communities, fostering Indigenous leadership, enhancing access, reforming policies, and building community-driven partnerships, ICT education can become a tool for cultural empowerment and economic justice, disrupting the cycle of marginalisation and fostering an inclusive digital future. Therefore, the significance of decolonising computing education extends beyond the classroom. Engaging students through culturally relevant curricula enhances their learning experiences and outcomes, leading to increased retention and success rates. Moreover, empowering First Nations communities through ICT education can catalyse economic development by creating pathways to employment and entrepreneurship in the technology sector \cite{li2023adapting,li2023current,li2025embedding}. 
Such empowerment contributes to bridging the digital divide and promoting social equity.

Decolonising ICT education is both a strategic intervention and a transformative framework that directly interrupts each side of the exclusion  triangle. Interestingly, addressing the underrepresentation of First Nations peoples in ICT education requires a comprehensive approach that acknowledges and dismantles the colonial and neoliberal structures embedded within educational systems. By embracing critical pedagogy and committing to decolonising practices, educators and policymakers can create more inclusive and equitable ICT education landscapes that honour and integrate Indigenous knowledge systems, ultimately contributing to the social and economic empowerment of First Nations communities.

\section{Field Study: Illustrative Evidence for Decolonising Strategies}
\label{sec:field_study}

To explore the extent to which our CRED strategies are already reflected in current practice, we conducted three field studies: a handbook analysis, an institutional case study, and an examination of Indigenous ICT entrepreneurs. Together, these components illustrate the relevance of our proposed decolonisation roadmap (Section~\ref{sec:strategy}) by examining existing initiatives and Indigenous-led practices. The field study comprises: (1) a handbook analysis of ICT program descriptions across Australian universities; (2) an analysis of Indigenous engagement and recruitment practices, including sector-level annual reports and the QUT case study; and (3) a thematic review of Indigenous ICT entrepreneurs and their influence on decolonising computing education.

\subsection{Analysis of University Handbook Data}
This subsection presents a reproducible investigation into course handbooks and program outlines for Bachelor of Information Technology (or equivalent) offerings across 39 Australian universities, focusing on the prominence of industry alignment, employability, and Indigenous inclusion.

\subsubsection{Methodology}
\paragraph{Sampling and inclusion criteria.} All 39 Australian universities offering a Bachelor of Information Technology (or a clearly equivalent degree, e.g., Bachelor of Computing, Bachelor of ICT) were identified via the Tertiary Education Quality and Standards Agency (TEQSA) national register. For each university, the official 2025 program handbook or equivalent online course description was retrieved in March–April 2025. Only publicly accessible, English‑language program overview pages were included; internal documents or PDFs requiring login were excluded.

\paragraph{Coding procedure.} A deductive coding scheme was developed based on our CPE framework. Two researchers (one Indigenous, one non‑Indigenous) independently coded each program description using three primary categories: (1) \textit{industry orientation} – references to ``industry'', ``employability'', ``work‑integrated learning (WIL)'', ``career'', ``job‑ready''; (2) \textit{Indigenous engagement} – references to ``Indigenous'', ``Aboriginal'', ``Torres Strait Islander'', ``First Nations'', ``cultural inclusivity'', ``reconciliation''; (3) \textit{other cultural or social equity terms} – ``diversity'', ``equity'', ``social justice''. A keyword tally was recorded per university. Inter‑rater agreement was calculated on a random 20\% sample (8 universities) using Cohen’s kappa \cite{mchugh2012interrater}; disagreements were resolved through discussion, and the final tallies represent consensus.

\paragraph{Qualitative annotation.} In addition to the tally, each researcher wrote brief qualitative memos capturing how industry or Indigenous themes were framed (e.g., ``industry as partnership'', ``Indigenous as elective only''). These memos were then thematically synthesised to produce the narrative observations below.

\paragraph{Limitations.} The analysis is limited to publicly available program overviews, which may not reflect full curriculum content or informal Indigenous inclusion. Keyword tallies may undercount synonymous or implied references (e.g., ``community‑based projects'' without explicit ``Indigenous'').
\subsubsection{Observations}
\textbf{Industry and Career Orientation}:  
The summarised data highlight a significant emphasis on industry relevance and employability within ICT programs across Australian universities. The term ``industry'' appears 58 times across 34 institutions, indicating a broad commitment to aligning education with professional demands. Likewise, ``career'' is noted 39 times across 31 universities, underscoring a priority on career readiness. Work-integrated learning (WIL), including internships and placements, is referenced 19 times across 19 universities, reinforcing the practical, industry-aligned nature of these programs.

Qualitative insights align with these trends. For instance, the University of Canberra’s ICT program frequently highlights ``industry experience'', ``industry connections'', and WIL opportunities, reflecting a market-driven focus \cite{uc_it_program}. Similarly, James Cook University’s Bachelor of ICT program emphasises diverse WIL options and aims to equip students with ``job-ready'' skills and professional networks \cite{jcu_it_program}. RMIT University’s offering stands out with three mentions of WIL, spotlighting capstone projects guided by industry experts \cite{rmit_it_program}.

\textbf{Indigenous Engagement}:  
In contrast, Indigenous inclusion is scarcely addressed in ICT program descriptions. The summarised data show that only Australian Catholic University (ACU) and Charles Sturt University (CSU) reference ``Indigenous'' or ``First Nations'', while ``cultural inclusivity'' receives no mentions across all institutions, pointing to a notable oversight in culturally responsive education.

Qualitative reviews support this pattern. ACU uniquely embeds Indigenous Knowledges and perspectives into its ICT program, with graduate attributes including ``experience of Indigenous Knowledges and perspectives'' and ``respect for diversity and all cultures'' \cite{acu_it_program}. CSU notes the inclusion of ``subjects on Indigenous and ethics studies'' to foster understanding of social justice and cultural diversity in its program overview \cite{csu_it_program}. However, institutions like the Australian National University and the University of Sydney lack any mention of Indigenous or cultural inclusivity in their computing offerings, despite broader institutional Indigenous engagement strategies \cite{anu_programs, sydney_it_program}.

\subsubsection{Interpretation}
The pronounced focus on industry and career outcomes in Australian ICT programs mirrors the competitive job market’s demands \cite{li2027build}, with WIL and industry partnerships designed to enhance graduate employability and meet employer expectations. Yet, this market-centric approach appears to overshadow efforts towards cultural inclusivity, particularly concerning Indigenous perspectives, aligning with the paper’s critique of neoliberalism.

Several factors may contribute to this disparity. There could be a prevailing view that technical training should prioritise skill acquisition over cultural considerations, or a lack of resources and expertise to effectively weave Indigenous content into ICT education. This gap represents a missed opportunity to leverage Australia’s rich cultural heritage and address the unique needs and aspirations of Indigenous communities through technology, resonating with the paper’s call for critical pedagogy and Indigenous empowerment.

To address this imbalance, universities might explore integrating Indigenous perspectives into ICT curricula. This could involve developing units that examine the intersection of technology and Indigenous cultures, or forging collaborations with Indigenous organisations for hands-on learning experiences. Such steps could enrich the educational experience, support national reconciliation efforts, and foster a more inclusive society, aligning with the paper’s decolonising framework.

\subsubsection{Overview}
The analysis of ICT program handbooks from Australian universities reveals a strong orientation towards industry alignment and employability, as indicated by frequent references to industry, career, and work-integrated learning. Conversely, Indigenous engagement is minimally addressed, with only two institutions acknowledging this aspect. This imbalance underscores the importance of adopting a dual focus that merges market-relevant skills with cultural inclusivity, ensuring ICT education reflects Australia’s diverse demographic landscape and resists neoliberal dominance.

\subsection{Engagement and Recruitment Practices}
Given the lack of direct data on ICT, this study analysed engagement and recruitment practices for First Nations students and staff in general firstly.

\subsubsection{Universities Annual Report}
Recent annual reports published by Universities Australia have showcased a surge in growth of First Peoples in the higher education sector, thanks to continuous efforts in integrating Indigenous perspectives \cite{ua2019report, ua2020report, ua2021report, ua2022report, ua2023report, ua2024report}. Table \ref{tab:uareport} presents a portion of detailed numbers informed in these reports.

\begin{table}[htbp!]
\centering
\footnotesize
\caption{Indigenous Higher Education Indicators (2017–2023)}
\renewcommand{\arraystretch}{1.3}
\resizebox{\textwidth}{!}{
\begin{tabular}{>{\raggedright\arraybackslash}p{5cm} >{\raggedright\arraybackslash}p{2.5cm} >{\raggedright\arraybackslash}p{2.5cm} >{\raggedright\arraybackslash}p{4.5cm}}
\toprule
\textbf{Category} & \textbf{2017} & \textbf{2018} & \textbf{2023} \\
\midrule
\textbf{Undergraduate Enrolments} & 13,528 & 13,936 & 14,447 \\
\textbf{Postgraduate Coursework Enrolments} & 2,372 & 2,508 & 3,219 \\
\textbf{Postgraduate Research Enrolments} & 590 & 641 & 717 (including PhDs) \\
\textbf{Undergraduate Completions} & 1,774 & 1,811 & \textasciitilde1,880 (52.9\% of 3,555 total completions) \\
\textbf{Postgraduate Coursework Completions} & 753 & 804 & \textasciitilde977 \\
\textbf{Postgraduate Research Completions} & Not stated separately & 54 & 79 \\
\textbf{Total Indigenous Staff} & \textasciitilde1,331 & 1,454 & Not directly stated; increases in both academic and professional roles reported \\
\textbf{PVC/DVC Indigenous Positions} & Not available & 22 PVC/DVC roles & 11 DVC, 23 PVC, 80+ other senior positions \\
\textbf{Cultural Safety Training (Staff)} & Present (some institutions mandatory) & Not specifically detailed & 32 institutions provided it \\
\textbf{Cultural Safety Training (Students)} & Not reported & Not reported & 25 institutions provided it \\
\textbf{Formal Racism Reporting Mechanisms} & Not stated & Not stated & 80\% (28 institutions) had formal mechanisms \\
\bottomrule
\end{tabular}
}
\label{tab:uareport}
\end{table}

Several successes were noted across the reports, reflecting progress in Indigenous higher education encompassing (a) student participation, (b) staff and leadership, and (C) cultural and institutional initiatives. Enrolment growth was significant, with a 141.3\% increase from 2006 to 2020, and completions rose, with 3,555 in 2023 compared to fewer than 3,500 in 2022. Graduate employment outcomes were strong, with 76.8\% of Indigenous undergraduates in full-time employment four months post-completion in 2021, compared to 68.8\% for non-Indigenous. Indigenous staff numbers doubled since 2005, with academic staff increasing by 119.5\% by 2021. Leadership roles expanded, with 26 universities having a Pro Vice-Chancellor Indigenous or higher by 2020, and over 100 Indigenous representatives on senior governing bodies by 2023. Universities implemented targeted support programs like the Indigenous Tutorial Assistance Scheme, and 92\% incorporated the Indigenous Strategy into strategic planning by 2019. Cultural safety training was offered by 32 institutions for staff and 25 for students by 2023, and Indigenous procurement policies were actively implemented by two-thirds of institutions.

Despite progress, several challenges persist, impacting Indigenous participation and leadership. First, completion rates lag significantly, with a 47\% nine-year completion rate for Bachelor degrees compared to 74\% for non-Indigenous. High withdrawal rates (4,487 in 2023) indicate retention issues, and underrepresentation in fields like STEM persists, with barriers including financial and cultural responsibilities. Second, Indigenous staff representation at 1.4\% in 2021 is far below parity. Third, racism and cultural safety concerns were acknowledged, with only 46\% of universities having explicit anti-racism initiatives by 2022. Finally, systemic barriers, historical inequities, and funding constraints were highlighted as ongoing challenges, particularly in research strategy implementation and pipeline development for academics.

\begin{table}[htbp!]
    \centering
    \caption{Illustration of Decolonisation Strategies}
    \footnotesize
\resizebox{\textwidth}{!}{
    \begin{tabular}{p{2cm} p{8cm} p{4.5cm}}
        \toprule
        \textbf{Strategy} & \textbf{Evidence} & \textbf{Assessment} \\
        \midrule
        Access and Support & Enrolment grew from 9,490 (2006) to 22,897 (2020), but dropped to 20,336 (2023). Support includes the Indigenous Tutorial Assistance Scheme, yet completion rates are 47\% (vs. 74\% for non-Indigenous). & Improved access is validated, but enhanced support is needed for retention. \\
        \midrule
        Curriculum and Pedagogy & Indigenous knowledge is embedded in curricula, with cultural safety training offered, though adoption varies. & Progress is validated, but full integration requires consistency. \\
        \midrule
        Staffing and Leadership & Indigenous staff increased significantly (119.5\% in academics by 2021), with leadership roles growing (e.g., 26 Pro Vice-Chancellors by 2020), yet parity (1.4\% vs. 3.1\%) and senior roles lag. & Growth is validated, but equity in leadership remains incomplete. \\
        \midrule
        Industry Community Partnerships & Partnerships with Elders and Indigenous businesses exist, supporting empowerment. & Validated as present, but impact on resisting neoliberalism needs clearer evidence. \\
        \midrule
        Policy and Funding & Indigenous Strategy and procurement policies are in place, though funding and systemic barriers persist. & Policies align with decolonisation, but require stronger resources and focus. \\
        \bottomrule
    \end{tabular}
    }\label{tab:decolonisation_strategies}
\end{table}

Table \ref{tab:decolonisation_strategies} summarises the illustration of decolonisation strategies in Universities Australia's annual reports from 2019 to 2023. The above success aligns with our CRED decolonisation strategies to an extent by showcasing positive developments, such as increased enrolments, staff growth, leadership, and curriculum integration, while also identifying persistent gaps, including completion rates, senior leadership representation, and funding adequacy. These results emphasise the importance of decolonised governance and Indigenous leadership in fostering inclusive educational environments. These findings suggest that while strides have been made, decolonisation remains a work in progress, requiring sustained effort to fully empower Indigenous communities and resist neoliberal and colonial frameworks. Next, we investigate a pioneer university's practice aligned with CRED.

\subsubsection{Institutional Case Study: Decolonising STEM Education at Queensland University of Technology (QUT)}

QUT has emerged as a leader in decolonising STEM education in Australia, particularly in engineering and information technology (IT). By implementing strategies that enhance Indigenous participation and success, QUT has achieved significant milestones, including being Australia's top university for Indigenous student enrolments in STEM-related fields. This case study examines QUT's multifaceted approach to decolonisation, focusing on five key areas: staffing and leadership, access and support, curriculum and pedagogy, industry and community partnerships, and policy and funding.

\textbf{Staffing and Leadership}:
QUT's commitment to Indigenous staffing and leadership is evident in its appointment of Prof. Les Dawes (Yirrganydji) as Assistant Dean (Engagement with Indigenous Australians) in the Faculty of Engineering \& Information Technology in 2023 \cite{create2024closing}. Prof. Dawes leads initiatives such as on-Country engineering immersion camps and Dean’s bursaries (\$3,000 for outstanding Aboriginal engineering students), which have directly increased Indigenous enrolment \cite{create2024closing}. The Indigenous Australian Employment Strategy 2023--2025 aims to increase Indigenous staff representation and support their professional development through mentoring and cultural leave \cite{qutemployment2023}. Research by Pechenkina \textit{et al.} validates this approach, demonstrating a strong correlation between Indigenous staff presence and student commencement numbers, as well as a moderate positive correlation with completion rates \cite{pechenkina2011indigenous}.

\textbf{Access and Support}: 
QUT has developed targeted programs to provide Indigenous students with early exposure to STEM and support their academic journey. The ASPIRE Mentorship Program pairs Indigenous high school students (Years 10--12) with academic mentors, fostering interest and confidence in STEM fields \cite{create2024closing}. The START QUT (STEM Intensive) program offers a two-week intensive study experience in a first-year STEM unit, including accommodation, meals, and social activities for students from outside Brisbane, creating a supportive environment for academic exploration \cite{qutstart2025}. Additionally, cultural immersion programs on Country allow students to engage with engineering and IT within the context of their cultural identities, enhancing engagement and retention \cite{create2024closing}. These initiatives have contributed to QUT's leadership in Indigenous STEM enrolment, with 124 Indigenous students in the Faculty of Engineering in 2022, including 86 studying engineering---the highest among Australian universities \cite{create2024closing}.

\textbf{Curriculum and Pedagogy}:
QUT integrates Indigenous Australian cultures, knowledges, and perspectives into its STEM curricula to make education more culturally relevant. The Graduate Certificate in Education (STEM in Education) encourages educators to critically reflect on their practices and incorporate Indigenous perspectives into STEM teaching, fostering a decolonised learning environment \cite{qut_stem_program}. The Carumba Institute, dedicated to Indigenous-led research, influences STEM curricula by promoting Indigenous epistemologies and sovereignty in academic inquiry \cite{qutfaculty2024}. These efforts ensure that STEM education is inclusive and resonates with Indigenous students, addressing historical disconnection and promoting academic success.

\textbf{Industry and Community Partnerships}:
QUT builds strong ties with Indigenous communities through initiatives like the Carumba Institute and cultural immersion programs. The Carumba Institute promotes Indigenous-led research, collaborating with communities to ensure that STEM education aligns with their needs and priorities \cite{qutfaculty2024}. Cultural immersion programs on Country provide students with authentic experiences that integrate engineering and IT with Indigenous culture, enhancing participation and relevance \cite{create2024closing}. Additionally, QUT publishes the International Journal of Critical Indigenous Studies, offering a platform for Indigenous scholars to share research that challenges colonial narratives and promotes Indigenous epistemologies \cite{qut_stem_program}. These partnerships ensure that STEM education is community-driven and culturally grounded.

\textbf{Policy and Funding}:
QUT's policies and funding provide a sustainable framework for decolonisation. The Indigenous Australian Employment Strategy 2023--2025 sets specific targets for increasing Indigenous staff representation and supports their career development \cite{qutemployment2023}. Funding for programs like ASPIRE, START QUT, and Dean’s bursaries ensures that Indigenous students have access to financial and academic support \cite{create2024closing}. The Campus to Country: Positioning Strategy (2020) further embeds Indigenous perspectives across the university, reinforcing QUT’s commitment to equity \cite{qut_stem_program}. These efforts drive long-term inclusion in STEM education.

QUT’s multifaceted approach to decolonising STEM education demonstrates that culturally responsive strategies can significantly increase Indigenous participation and success. By focusing on access, curriculum, staffing, partnerships, and policy, QUT has created an inclusive environment that values Indigenous knowledges and fosters academic excellence. This case study highlights the importance of institutional commitment to decolonisation and provides a model for other universities to follow.

\subsection{Influences of  Indigenous ICT Entrepreneurs}
The purpose of decolonising computing education spans redressing historical injustice and power imbalances, enriching innovation through diverse epistemologies, promoting social justice and equity, as well as building community sovereignty over data and technology. In this regard, Indigenous entrepreneurs have a unique position to support First Peoples students and their communities.

\subsubsection{Thematic Analysis on Indigenous ICT Entrepreneurs}

\begin{table}[htbp!]
\centering
\footnotesize
\caption{Indigenous Entrepreneurs and Their Impact on Decolonising Computing Education}
\renewcommand{\arraystretch}{1.0}
\begin{tabular}{p{2cm} p{2.5cm} p{8cm}}
\toprule
\textbf{Entrepreneur} & \textbf{Enterprise} & \textbf{Impact on Decolonising Computing Education} \\
\midrule
Jack Reis & Baidam Solutions & Promotes Indigenous participation in cybersecurity; uses a profit-with-purpose model to invest in community training and jobs; challenges tech elitism and decentralises digital literacy; offers various scholarships to support First Peoples students. \\
\addlinespace

Kayla Cartledge & Our Songlines & Builds culturally safe learning experiences rooted in Indigenous ways of knowing; fosters community storytelling and inclusive technology development. \\
\addlinespace

Prof. Angie Abdilla & Old Ways, New & Integrates Indigenous design principles into AI and robotics; redefines human-technology relationships through relationality and ethics. \\
\addlinespace

Mikaela Jade & Indigital & Uses AR and digital platforms to preserve and teach Indigenous knowledge; pioneers culturally-grounded tech pedagogy; empowers First Nations students with digital skills. \\
\addlinespace

Nola Turner-Jensen & Crackerjack Education & Develops digital education resources tailored to Indigenous students and teachers; embeds First Nations perspectives in mainstream curricula and teacher training. \\
\addlinespace

Martin Hughes \& John Dallwitz & Ara Irititja Software & Provides a culturally safe digital archiving system for Anangu communities; empowers local data sovereignty and digital heritage preservation. \\
\addlinespace

Michael Christie, Yiŋiya Guyula, John Greatorex & Yolŋu Digital Educators (e.g., Teaching from Country) & Enables remote Indigenous elders to co-teach university courses using digital tools; centres Yolŋu epistemologies in academic settings. \\
\addlinespace

Kieran Hynes & Willyama Services & Founder of the only 100\% Indigenous‑ and veteran‑owned cybersecurity firm; provides culturally‑sensitive ICT training and employment pathways; builds Indigenous vocational access to IT and cyber sectors; challenges exclusion and creates place‑based career programs. \\
\addlinespace

Dion Devow & Darkies Design & Brings Indigenous culture into design and ICT services; promotes Indigenous ownership in tech branding and communication. \\
\addlinespace

Dean Foley & Barayamal & Runs Indigenous startup incubators; democratises access to tech entrepreneurship and promotes social innovation from First Nations perspectives. \\
\addlinespace

Natasha Short & Future Weavers & Facilitates regional ICT training and digital empowerment programs for Indigenous communities; builds grassroots capacity through story and skill. \\
\addlinespace

Luke Harris & D:HIVE & Provides a platform for Indigenous digital entrepreneurs; fosters innovation and economic inclusion through technology hubs and collaboration. \\
\bottomrule
\end{tabular}
\label{tab:entrepreneur}
\end{table}

Table~\ref{tab:entrepreneur} presents Indigenous Australian entrepreneurs who serve as exemplary role models for First Nations ICT students. These leaders inherently advocate for policies and initiatives that benefit their communities, thereby creating opportunities that address original exclusion rooted in underrepresentation \cite{rankin2021black}. For instance, Jack Reis of Baidam Solutions, an Indigenous‑owned cybersecurity firm, offers scholarships to support Aboriginal and Torres Strait Islander students in STEM fields. Partnering with institutions such as ECU, UQ and ANU, Baidam additionally reinvests over 50\% of its profits into regional and remote communities, collaborates with organisations like Supply Nation and Google, and delivers workshops blending cybersecurity education with Indigenous storytelling, all in service of closing participation gaps \cite{reis2020baidam}.

Similarly, Mikaela Jade’s Indigital demonstrates comparable commitment. As the founder and CEO of Australia’s first Indigenous edu‑tech company, Jade has delivered digital skills training, spanning augmented reality, animation, coding and cultural storytelling, to over 1,000 primary and secondary students and dozens of teachers. Her leadership has extended to large-scale, community‑centred initiatives such as the ``Caring for Country'' program co‑designed with Rio Tinto, which integrates AI, LiDAR mapping, IoT sensors and VR/AR technologies to address environmental challenges and empower First Nations communities \cite{mudditt2021founder}. Indigital partners with tech giants like Microsoft and Telstra to support digital inclusion in regional areas, while Jade herself sits on global platforms such as the WEF Metaverse Steering Committee and the UN Permanent Forum on Indigenous Issues. 

Together, Reis and Jade exemplify the transformative potential of Indigenous ICT leadership. They leverage entrepreneurial agency to navigate structural barriers, harnessing policy mechanisms, forging strategic partnerships, and recirculating economic value to Indigenous communities. Their initiatives recast tech education as a culturally grounded, community‑owned enterprise rather than a commodified service, thereby advancing epistemic justice and socio‑economic empowerment for Aboriginal and Torres Strait Islander peoples. Collectively, these Indigenous entrepreneurs are redefining ICT education by embedding cultural knowledge into digital platforms, challenging neoliberal educational models, and promoting community empowerment. Their work not only preserves Indigenous heritage but paves the way for a more inclusive and representative technological landscape.

Decolonising computing education is essential as a matter of justice for Indigenous peoples and as a catalyst for richer innovation, equitable access, and sustainable technology development. The tangible successes of First Nations ICT entrepreneurs provide compelling empirical evidence: when Indigenous knowledge, governance, and values are woven into the fabric of computing, both communities and the broader society benefit. This underscores that decolonisation is not a sideline reform but a central imperative for the future of computing education and practice.

\subsubsection{Risks and Negative Consequences}
While Indigenous ICT entrepreneurs contribute significantly to education and empowerment, it is essential to critically examine how their participation may affect the broader project of decolonising computing education.
\begin{itemize}
    \item \textbf{Entanglement with Neoliberal Market Logics}: Indigenous ICT enterprises operating within neoliberal frameworks may inadvertently reinforce the commodification of education \cite{adam2019digital}. Rather than challenging colonial power structures, entrepreneurial success can align Indigenous agency with market imperatives, thereby enabling capitalist values to infiltrate educational practices and curriculum design. This undermines efforts to centre Indigenous pedagogies and epistemologies in computing education and risks reinforcing colonial logics through seemingly inclusive practices.
    \item \textbf{Erosion of Hybrid Economic Principles}: Hybrid economy scholarship emphasises maintaining customary, communal, and capitalist economic relations in balance. However, pressures to scale or meet funding metrics may lead entrepreneurs to prioritise growth over cultural continuity. As a result, the computing curriculum they influence may drift towards mainstream, industry-aligned content, diminishing space for Indigenous knowledge systems and shared governance models.
    \item \textbf{Policy Inclusion without Epistemic Authority}: Programs such as the Indigenous Procurement Policy (IPP) facilitate inclusion, but often do not transfer real decision-making power to Indigenous educators or communities \cite{denny2020assessing}. Such policy instruments may institutionalise tokenistic participation rather than enabling collective curriculum control, leaving colonial educational structures intact.
    \item \textbf{Structural Barriers and Constraints}: Systemic inequities, such as limited access to capital, persistent bias, and requirements to redistribute profits within kinship networks, can constrain Indigenous entrepreneurial sustainability. When entrepreneurial initiatives contribute to curriculum change, these constraints may limit the depth and durability of reform, especially in less-resourced institutions.
    \item \textbf{Risk of Commodifying Inclusive Education}: Entrepreneur-led curriculum innovations risk being repackaged into standardised ``solutions'' compatible with global frameworks. In computing education, such standardisation may prioritise efficiency and scalability, sidelining reflexive, culturally grounded pedagogies that are essential to decolonising practice.
\end{itemize}

\noindent From a decolonising education perspective, Indigenous ICT entrepreneurship must be critically interrogated, not merely celebrated. True transformation requires that entrepreneurial influence be accompanied by structural reforms: curriculum co-governance by Indigenous communities, hybrid economic stewardship, and resisting commodified educational practices. Only under these conditions can entrepreneurship contribute to decolonising computing education rather than reproducing colonial‑capitalist dynamics.

Overall, the field study highlights systemic challenges and opportunities in decolonising ICT education. The handbook analysis revealed a market-driven curriculum with minimal Indigenous inclusion. Engagement and recruitment practices showed limited First Nations participation in ICT disciplines. Indigenous entrepreneurs illustrate the broader benefits of decolonisation, though potential risks remain. These findings, shaped by the contributions of First Nations co-author, support the strategies proposed in Section~\ref{sec:strategy} and underscore the need for continued efforts towards cultural relevance and equity in ICT education.

\section{Assessing Readiness for Change: Survey Insights}
\label{sec:survey}
Decolonising ICT education empowers Indigenous communities by integrating their knowledge and priorities while equipping both First Nations and non-Indigenous learners to challenge colonial biases, fostering technology that serves all societies equitably. Unfortunately, Indigenous students may experience both societal and internalised prejudice in ICT education, stemming from stereotypes, culturally alienating curricula, and systemic exclusion, which together discourage participation and reinforce the false notion that technology and Indigenous identity are incompatible \cite{gibbs2022effects}. Therefore, we conducted an online survey to evaluate attitudes of ICT students towards decolonisation.

\subsection{Methodology and Limitations}

This study employed a mixed-methods approach combining a survey of computing students and staff with an analysis of publicly available university programme documents. The survey utilised a convenience sampling approach, recruiting participants through university email lists and course announcements in a large computing school with 5000+ enrolments. Hosted on Qualtrics, the survey consisted of 12 questions tailored to the study’s objectives, including Likert-scale items (1 = least, 5 = most) assessing perceptions, experiences, pedagogy, preferred support mechanisms, overall readiness, and qualitative insights. Data collection occurred over four months, with ethical approval obtained from the university’s Human Research Ethics Committee (Approval No. 2025/HE000203). Informed consent was secured via an online form. Quantitative analysis was performed using MATLAB 2022a, calculating means, medians, standard deviations, and frequency distributions.

A complementary co-designed scoping review examined the broader landscape of Indigenisation in Australian IT and computing education. The review combined analysis of academic literature and institutional materials with Indigenous co-design, consultations with First Peoples stakeholders, and student perspectives to examine how Indigenous knowledges, pedagogies, and leadership are represented within computing education. As part of this broader research programme, course handbooks and programme descriptions for Bachelor of Information Technology (or equivalent) programmes across 39 Australian universities were also examined to assess the relative emphasis placed on industry alignment, employability, and Indigenous inclusion. The detailed methodology and findings of the co-designed scoping review can be seen in \cite{li2026scoping}. In the present study, we draw on its relevant findings to contextualise the argument that the strong emphasis on industry alignment and employability within IT curricula should be considered alongside the comparatively limited and uneven representation of Indigenous perspectives.

A total of 293 fully completed survey responses were analysed. Participants were predominantly aged 18–24 (67\%), with 41\% enrolled in a Master’s programme and 35\% in a Bachelor’s programme. The sample was largely non-Indigenous (96\%) and male (61\%). Notably, eight participants self-identified as First Nations (Aboriginal and/or Torres Strait Islander) after data collection. Additional cultural and contextual insights were provided by Indigenous co-author on the research team. Only eight Indigenous students (2.7\% of the sample) completed the survey, compared to the Australian population parity of 3.8\% \cite{abs2021}. Rather than treating this small number as a statistical weakness, we follow Slaton and Pawley (2018) in recognising that small‑n research on marginalised populations is \textit{constitutive of the very marginalisation under study} \cite{slaton2018power}. The underrepresentation of Indigenous voices in our survey is not a sampling accident but a direct measure of systemic exclusion: low enrolment, high attrition, and institutional barriers documented throughout this paper. Consequently, we do not generalise statistically from these eight responses. Instead, we treat them as qualitatively rich signals that, when triangulated with case study evidence (Sections 6.2–6.3) and Indigenous entrepreneurial narratives (Table 5), provide validated insights. We explicitly invite replication with larger, more representative Indigenous samples as Indigenous ICT participation grows – a goal our decolonisation strategies aim to achieve.

The study acknowledges limitations such as potential social desirability bias, particularly regarding support for integrating Indigenous knowledge, and the single-institution context of the survey, which may limit generalisability. From a critical pedagogy perspective, the underrepresentation of Indigenous voices in the sample itself highlights the systemic barriers this research seeks to address.

\subsection{Data Overview}
The survey provides insights into students’ preparedness and institutional gaps, critical for assessing readiness through a CPE lens, which emphasises power imbalances and resource allocation. Q1-Q4 are demographic questions as presented above. Note that Q5-Q7, and Q15 have been removed as relevant data have been published in another paper. Table~\ref{tab:survey_comparison} presents a comparison of means and standard deviations between Indigenous (\(n = 8\)) and non-Indigenous (\(n = 285\)) students, highlighting significant disparities that reflect structural inequalities.

\begin{table}[ht!]
\centering
\caption{Comparison of Survey Responses Between Indigenous and Non-Indigenous Students}
\label{tab:survey_comparison}
\footnotesize
\begin{tabular}{p{1cm} p{3.5cm} p{2.5cm} p{3.5cm} p{1cm}}
\toprule
Question & Description & Indigenous Mean (SD) & Non-Indigenous Mean (SD) & Difference \\
\midrule
Q8 & Familiarity with Indigenous issues (\% Yes) & 75\% & 14\% & +61\% \\
Q9 & Understanding of key issues & 4.3 (0.7) & 3.9 (0.8) & +0.4 \\
Q10 & Awareness of today's challenges & 3.8 (0.9) & 2.0 (1.1) & +1.8 \\
Q11 & Participation in relevant training & 4.0 (0.8) & 2.9 (1.2) & +1.1 \\
Q12 & Helpfulness of prior training & 4.7 (0.5) & 3.4 (1.2) & +1.3 \\
Q13 & relevance of Indigenous perspectives to IT & 4.3 (0.7) & 3.0 (1.3) & +1.3 \\
Q14 & Perceived differences from Western methods & 4.6 (0.5) & 3.6 (1.1) & +1.0 \\
Q17 & Readiness to engage with indigenised curriculum & 4.4 (0.5) & 3.3 (1.2) & +1.1 \\
Q19 & Overall readiness & 4.4 (0.5) & 3.3 (1.2) & +1.1 \\
\midrule
Q20 & Qualitative insights & \multicolumn{3}{p{8cm}}{Please share your insights on decolonising computing education.} \\
\bottomrule
\end{tabular}
\end{table}

The comparison table reveals stark disparities between Indigenous and non-Indigenous students in their familiarity with Indigenous issues, support for curriculum integration, and readiness to engage with an indigenised curriculum. Indigenous students reported significantly greater familiarity with Indigenous issues, with 75\% indicating awareness compared to only 14\% of non-Indigenous students (Q8). They also demonstrated a slightly deeper understanding of key topics such as colonisation, Indigenous rights, and cultural heritage, with a mean score of 4.3 versus 3.9 for their non-Indigenous counterparts (Q9). However, non-Indigenous students exhibited notably lower awareness of contemporary challenges faced by First Peoples, including socioeconomic disparities and infrastructural inequities (mean scores of 2.0 vs. 3.8 in Q10).

A higher proportion of Indigenous students had participated in formal or informal training on Indigenous issues (mean of 4.0 vs. 2.9 in Q11), and they rated the effectiveness of such training more favourably (4.7 vs. 3.4 in Q12). Furthermore, Indigenous students were more attuned to the pedagogical differences between Indigenous and Western teaching approaches, reflected in a mean support score of 4.6 compared to 3.6 among non-Indigenous students (Q14). This awareness translated into a significantly higher readiness to engage with an indigenised curriculum (4.4 vs. 3.3 in Q17). Collectively, these findings highlight the urgent need for institutions to address these disparities through targeted education and support initiatives, particularly aimed at non-Indigenous students, to foster equitable engagement with decolonised curricula. This aligns with critical pedagogy’s goal of empowering marginalised voices and fostering reflexive, inclusive learning environments.

Interestingly, both Indigenous and non-Indigenous students recognised the relevance of learning Indigenous perspectives within their ICT programs, though the degree of perceived relevance differed (4.3 vs. 3.0 in Q13). To bridge this gap and enhance readiness for curriculum decolonisation, culturally safe learning environments must be established. Cultural safety training is essential in promoting respectful and inclusive engagement, yet its current scarcity contributes to the cultural alienation of Indigenous students and hinders the effective implementation of indigenised curricula. Addressing this gap is imperative for advancing equity and fostering genuine intercultural dialogue within ICT education. Key aspects that need to be addressed include:

\begin{itemize}
    \item \textbf{Historical Context:} Understanding the impacts of colonisation on Indigenous peoples and how these historical injustices continue to affect education and employment opportunities.
    \item \textbf{Indigenous Knowledge Systems:} Recognising the value of Indigenous knowledge and its potential integration into ICT curricula.
    \item \textbf{Cultural Protocols:} Learning about appropriate ways to engage with Indigenous communities and respect their cultural practices.
    \item \textbf{Data Sovereignty:} Understanding the importance of Indigenous data sovereignty and ethical data handling practices.
\end{itemize}

\noindent The absence of comprehensive cultural awareness training means that educators and students may lack the necessary knowledge and sensitivity to create an inclusive environment, perpetuating stereotypes and biases.

\begin{figure*}[ht!]
    \centering
    \begin{subfigure}{0.48\textwidth}
        \centering
        \includegraphics[width=1\linewidth]{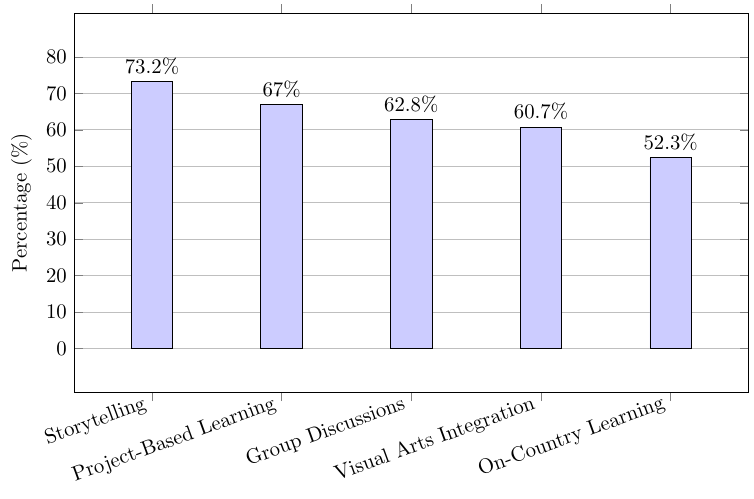}
        \caption{Preferred Indigenous Ways of Learning (Q16)}
        \label{subfig:learning}
    \end{subfigure}
    \begin{subfigure}{0.48\textwidth}
        \centering
        \includegraphics[width=1.01\linewidth]{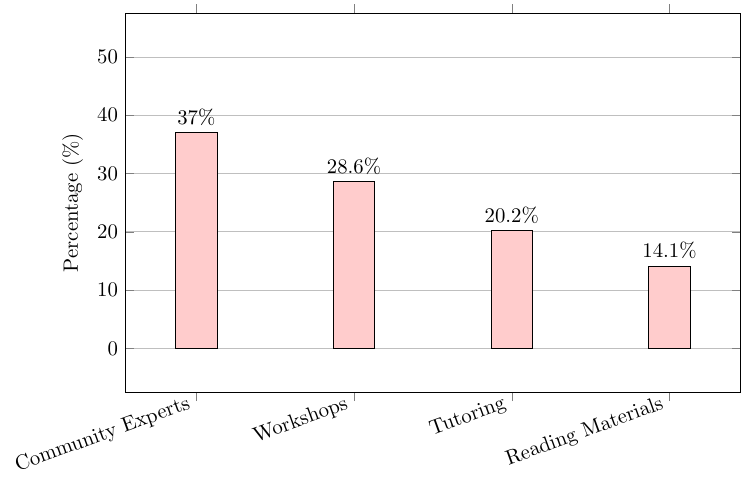}
        \caption{Preferred Support Mechanisms (Q18)}
        \label{subfig:support}
    \end{subfigure}    
    \caption{Preferred Support Mechanisms and Teaching Methods for Integrating Indigenous Perspectives}
    \label{fig:distribution}
\end{figure*}

Fig. \ref{fig:distribution} presents the percentage of students who selected each teaching method in Q16 and the percentage of students who selected each support mechanism in Q18. In detail, Storytelling was the most preferred method, selected by 73.22\% of respondents, indicating a strong preference for narrative-based learning that aligns with Indigenous oral traditions. Meanwhile, Access to Community Experts was the most preferred mechanism, selected by 37.0\% of respondents, indicating a strong desire for authentic, community-driven support. Such a preference supports critical pedagogy’s emphasis on inclusive and culturally relevant teaching methods.

\subsection{Qualitative Themes}

Analysis of open‑ended responses (Q20, \(n = 187\) comments) revealed four recurring themes. Responses were anonymous, so we cannot provide demographic identifiers; however, the diversity of views – from strong support to outright scepticism – is evident. We treat all quotes as indicative of student attitudes, noting that the small number of Indigenous voices in the sample (\(n = 8\)) is itself a measure of systemic exclusion \cite{slaton2018power}.

\paragraph{Theme 1: Support for inclusivity, ethical technology and cultural awareness.}
Many students saw value in learning Indigenous perspectives, particularly for responsible data use and inclusive design.

\begin{quote}
\emph{``Adding Indigenous perspectives to ICT helps everyone understand culture, use data responsibly, and make technology more inclusive.''} (Respondent A)
\end{quote}

\begin{quote}
\emph{``I think it's really important to include Indigenous perspectives in the ICT curriculum to help everyone understand and respect the culture better. It would be great to learn about how technology affects Indigenous communities and how it can help support their languages and stories.''} (Respondent B)
\end{quote}

These comments align with critical pedagogy’s emphasis on ethical reflexivity and challenge the neoliberal assumption that technology is value‑neutral. They also echo generative justice princi in \cite{eglash2016marx}, where technology serves community‑defined purposes rather than extractive market logics.

\paragraph{Theme 2: Scepticism about relevance to ICT.}
A notable minority expressed doubt about the connection between Indigenous perspectives and technical ICT skills.

\begin{quote}
\emph{``I understand the issues they face, however this is a Uni degree and I have not signed up to learn about this culture as a part of my degree.''} (Respondent C)
\end{quote}

\begin{quote}
\emph{``I fail to understand how learning about a culture that never evolved should influence my learning about a technology, systems, processes and people that are advancing society.''} (Respondent D)
\end{quote}

Such scepticism exemplifies the commodification of education, where curriculum is valued almost exclusively for employability outcomes. Our CPE framework argues that this market logic actively resists cultural inclusion. Addressing this requires demonstrating how Indigenous epistemologies can enhance technical problem‑solving – for instance, through ethnocomputing examples where cultural practices embed computational thinking \cite{lachney2021generative}.

\paragraph{Theme 3: Practical suggestions for integration.}
Many students offered concrete, constructive pathways.

\begin{quote}
\emph{``Invite Indigenous guest speakers and professionals to share their experiences in technology related careers.''} (Respondent E)
\end{quote}

\begin{quote}
\emph{``Include case studies that highlight successful Indigenous‑led tech initiatives, inviting Indigenous guest speakers, and incorporating projects that explore how technology can support Indigenous communities (e.g., language preservation, land mapping).''} (Respondent F)
\end{quote}

These suggestions align with our CRED strategy of \textit{reframing} curriculum through community experts and \textit{empowering} culturally inclusive participation. They also reflect the co‑design principles advocated by Indigenous entrepreneurs like Mikaela Jade (Indigital) and Jack Reis (Baidam Solutions) – see Table 5.

\paragraph{Theme 4: Demand for authentic, structural change – not tokenism.}
A smaller but critical group of respondents warned against superficial inclusion.

\begin{quote}
\emph{``Have any mob actually asked for this? Feels like every educational paradigm shift shoved through […] without much thought as to whether the context demands it. It also feels weird to try and dress up what is essentially a western coloniser field with first nations cultural teaching techniques.''} (Respondent G)
\end{quote}

\begin{quote}
\emph{``Don't just add a `Welcome to Country' slide. Give us budget for Indigenous tutors, on‑Country intensives, and a say in what we learn. Otherwise it's just performance.''} (Respondent H)
\end{quote}

These comments underscore the insufficiency of symbolic recognition without resource redistribution – a core CPE concern. They reinforce our recommendation that decolonisation requires structural change: Indigenous co‑governance of curriculum (Section 9), not merely cultural awareness modules.

\paragraph{Synthesis.}
Collectively, these themes indicate that while many students are receptive to decolonisation, they are not yet fully prepared for its implementation without institutional investment in community partnerships, culturally safe training, and curricula that demonstrate the technical relevance of Indigenous epistemologies. The scepticism expressed by some reflects the dominant neoliberal framing of education as employability preparation; overcoming this requires explicit pedagogical strategies that bridge cultural knowledge and computational thinking, as demonstrated in ethnocomputing and generative justice research.

\subsection{Institutional Readiness}

The survey data underscore significant challenges hindering institutions’ ability to implement decolonised IT curricula, rooted in systemic issues of resource allocation and educational prioritisation. Students demonstrated limited awareness of today's challenges, as evidenced by mean scores of approximately 2.0 on a 5-point scale in question Q10, with 55 to 60\% of respondents rating their knowledge as minimal. This low familiarity reflects institutional neglect of Indigenous education, perpetuating Eurocentric curricula that marginalise alternative knowledge systems. 

Furthermore, moderate agreement on the relevance of Indigenous perspectives to IT, with an overall mean score of 3.04 for Q13, coupled with comments from Q20, indicates resistance among some non-Indigenous students, who struggle to see connections between cultural perspectives and technical disciplines. This scepticism underscores the need for institutions to articulate clear, IT-relevant applications of Indigenous knowledge to bridge this gap, aligning with critical pedagogy’s call for transformative education that challenges dominant narratives. 

Additionally, a strong demand for support mechanisms, such as workshops on Indigenous issues, endorsed by 28.6\% of respondents, and access to community experts, favoured by 37.0\% in Q18, highlights a critical gap in institutional resources. This resource deficiency, tied to how resources are allocated structurally, limits the capacity to deliver comprehensive Indigenous education. Addressing these challenges requires significant institutional investment to bridge knowledge gaps, demonstrate relevance, and provide robust support structures, thereby fostering an equitable and inclusive educational environment.

The findings demonstrate that truly transformative computing curricula must integrate First Peoples’ knowledge systems through the development of emerging, culturally grounded content; adopt Indigenous pedagogies alongside inclusive assessment practices; pursue systemic reforms supported by community-driven strategies; and strengthen pathways into technology employment for Indigenous students. Although readiness surveys reveal support among learners for decolonised curricula, most students acknowledge they are not yet fully prepared for implementation (4.4 vs. 3.3 between Indigenous and non-Indigenous in Q19).  By foregrounding Indigenous values, as exemplified by initiatives such as Canada's Indigenous Clean Energy projects \cite{canada2023cleanenergy}, these approaches confront the commodification of education, advance epistemic justice, and promote both equitable representation and economic empowerment for Indigenous students. By adopting such approaches, institutions can empower students to become agents of change, promoting social justice through technology, aligning with the transformative goals of critical pedagogy. 

\section{Further Discussion}
\label{sec:discussion}
\subsection{Institutional Governance, Employability, and Representation}

Our field study identified a persistent tendency for Australian ICT schools to prioritise employability, aligning curriculum with industry demands, over Indigenous inclusion. This market-driven emphasis raises concern about the risk of reproducing neoliberal rationalities within decolonising agendas. The limited inclusion of Indigenous voices in school-level governance and curriculum decision-making leaves such agendas susceptible to being co-opted by dominant economic frameworks.

Recent data underscores the ongoing issue of underrepresentation. The 2021 Australian Census reported that only 1,402 Indigenous Australians were employed in the ICT sector \cite{boladeras2023diversity}, out of a national Indigenous population exceeding 983,000 \cite{abs2023estimate}. This marginal presence in the ICT workforce suggests systemic barriers to participation remain unresolved. Our fieldwork further indicated a lack of clear and accessible pathways from computing education into technical or professional ICT roles for Indigenous students. In the absence of direct access to ICT professionals, the study drew upon the experiences of Indigenous tech entrepreneurs (e.g., Jack Reis, Mikaela Jade) as alternative insights into possible impacts.

Simultaneously, sector-wide governance efforts report positive growth in Indigenous leadership. Universities Australia’s Indigenous Strategy Annual Reports (2019-2024) document improvements in Indigenous representation at the institutional leadership level, as universities commit to access, retention, cultural safety, and staff advancement. QUT’s initiatives in STEM have led to the championship in Indigenous enrolment and burgeoning Indigenous leadership initiatives at the university level. However, these gains have not consistently translated into strategic governance authority over ICT curriculum design and school-level educational goal‑setting.

This disjunction, between representational gains at the institutional level and limited influence on discipline-specific governance, poses a significant barrier to transformative change. If Indigenous communities remain excluded from setting educational goals and shaping curricula, then aims such as employability and innovation risk reinforcing dominant market logics rather than responding to community-defined priorities. Without structures that empower Indigenous leadership within ICT schools and give authority over what counts as success in education, decolonising computing risks being reduced to inclusion within existing frameworks rather than reimagining them.

Admittedly, interpretation of sectoral representation remains constrained by the limitations of existing public data. The 2021 Census aggregates ICT roles without fine-grained occupational breakdowns or indication of career stage, educational background, or mobility pathways. University reporting mechanisms also tend to present Indigenous enrolment and staffing data at the institutional level, masking disciplinary-specific dynamics. These limitations necessitate triangulating statistical data with qualitative insights from case studies, stakeholder interviews, and entrepreneurial narratives to build a more comprehensive understanding of structural challenges.

\textbf{Implications:} Addressing these concerns requires shifting the focus from representation alone to structural inclusion in governance. Co-governance models that position Indigenous leaders as partners in setting educational goals, developing curriculum, and assessing impact are necessary to de-link computing education from narrow economic rationales. At the same time, systemic interventions are needed to build sustainable pathways for Indigenous students into ICT careers, not only through entrepreneurship, but also through technician, developer, and analyst roles within industry and government. 

\subsection{Towards a Decolonised ICT Education}
No education system operates in a vacuum; it is inherently political, reflecting the values and power dynamics of the society it serves \cite{giroux2024teachers}. Computing education in Australia is profoundly influenced by colonialism and neoliberalism, which privilege Western epistemologies and market-oriented goals over Indigenous perspectives. This bias entrenches systemic inequalities, sidelining First Nations voices and perpetuating a cycle of exclusion. Decolonising ICT education is thus a political act, aimed at dismantling these structures to create a more equitable learning environment. First Nations knowledge systems and pedagogies are largely absent from mainstream ICT education, a neglect that directly contributes to the underrepresentation of Indigenous students in both academic programs and the ICT workforce. Such omission limits opportunities for First Nations individuals, also diminishes the richness of the discipline by excluding diverse, relational, and community-centred approaches to technology. Recognising and integrating these perspectives is essential for a more inclusive and innovative ICT education.

To empower First Nations communities, ICT education must undergo a process of decolonisation, led by First Nations professors and educators \cite{li2026developing}. Their leadership ensures that curricula reflect authentic Indigenous knowledge and values, moving beyond tokenism to foster genuine self-determination. This Indigenous-led approach positions ICT education as a vehicle for cultural reclamation and social equity, aligning technological advancement with community aspirations. First Nations individuals in ICT serve as vital role models, inspiring Indigenous students to pursue technology-related paths. Their visibility challenges prevailing stereotypes and demonstrates how ICT can address community-specific needs, from preserving cultural heritage to solving local challenges. Beyond individual success, these leaders often contribute back to their communities, amplifying the impact of their work and fostering a sense of possibility among the next generation.

The persistently low enrolment and retention rates of Indigenous students in ICT programs underscore the need for a decolonised curriculum. By embedding First Nations values and knowledge, educational offerings can become more relevant and welcoming to Indigenous learners, reducing barriers to participation. Such reform not only addresses attrition but also enriches the educational experience for all students, promoting a broader understanding of technology’s societal role. In the journey towards indigenising ICT education, computing educators must reposition themselves as learners rather than mentors. This shift demands humility and a commitment to engaging with First Nations knowledge systems authentically, without imposing external frameworks. By learning from Indigenous communities, educators can co-create a curriculum that respects and reflects diverse ways of knowing, dismantling colonial hierarchies in the process.

The research was co-designed and co-conducted with First Nations scholars, ensuring cultural sensitivity and alignment with Indigenous epistemologies. Their contributions included shaping research questions, designing survey instruments, interpreting data through an Indigenous lens, and ensuring adherence to principles like Indigenous data sovereignty (e.g., CARE principles: Collective benefit, Authority to control, Responsibility, Ethics). This collaboration enhanced the study’s authenticity and relevance to First Nations communities \cite{carroll2023care}. The participatory methodology, involving First Nations co-author and focusing on empowering Indigenous communities, aligns with critical pedagogy’s principles of co-creating knowledge and challenging dominant power structures. By prioritising Indigenous voices and community-driven outcomes, the research embodies Henry Giroux’s vision of education as a practice of freedom, fostering social justice and cultural empowerment in ICT education.

In summary, decolonising Australian ICT education requires confronting its political biases, centring First Nations knowledge, and embracing Indigenous leadership. We acknowledge that Australia’s Indigenous communities comprise over 300 distinct language groups with varied cultural practices and forms of agency; the examples presented here are illustrative, not exhaustive, and are not intended to homogenise First Nations peoples. This multifaceted approach promises to empower Indigenous communities while redefining ICT education as a space of equity, diversity, and social good.

\section{Recommendations from a CPE Intervention Perspective}
\label{sec:recommendation}

Drawing on the findings and critical analysis through a Critical Political Economy (CPE) lens, we propose actionable recommendations to advance the decolonisation of ICT education in Australia. These recommendations target reforms in curriculum governance, pedagogical practice, and sector-wide policy alignment to ensure Indigenous self-determination is embedded at the core of educational transformation.

\begin{figure*}[ht!]
    \centering
    \includegraphics[width=1\linewidth]{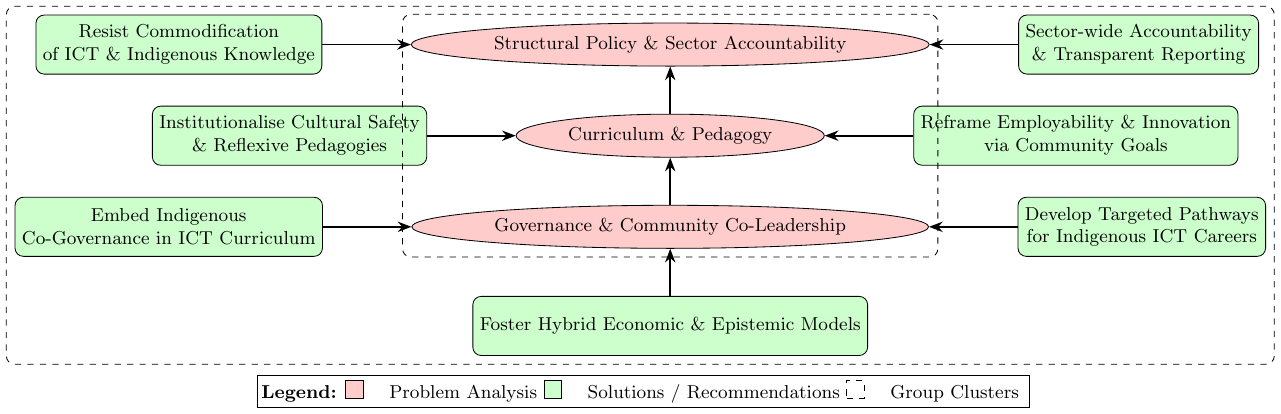}
    \caption{CPE Intervention Model for Decolonising ICT Education. The model illustrates three interconnected levels of intervention: Governance \& Community Co-Leadership, Curriculum \& Pedagogy, and Structural Policy \& Sector Accountability. Each level outlines targeted strategies designed to disrupt colonial power dynamics, resist market commodification, and promote Indigenous self-determination within ICT education. Vertical linkages highlight the dependency of curriculum and policy reforms on foundational governance structures that embed Indigenous agency in decision-making processes.}
    \label{fig:recom}
\end{figure*}

Figure~\ref{fig:recom} presents a CPE Intervention Model structured across three interconnected levels: \textit{Governance \& Community Co-Leadership}, \textit{Curriculum \& Pedagogy}, and \textit{Structural Policy \& Sector Accountability}. This layered framework reflects the systemic colonial power dynamics entrenched in educational institutions and outlines how targeted interventions can disrupt these structures.

The foundational level focuses on embedding Indigenous co-governance mechanisms within ICT schools and developing targeted pathways for Indigenous participation in ICT careers. These governance reforms are essential for enabling meaningful curriculum transformation. The second level addresses pedagogical strategies, advocating for institutionalised cultural safety training and reflexive teaching practices, alongside a reframing of employability and innovation through community-defined goals. These interventions ensure curricula are not superficially inclusive but are critically aligned with Indigenous epistemologies and socio-economic aspirations.

At the structural level, broader sector reforms are necessary to resist the commodification of Indigenous knowledge, enforce sector-wide accountability through transparent reporting, and foster hybrid economic and epistemic models that challenge neoliberal market logics \cite{fritz2007traditional}. The vertical linkages in the diagram signify the interdependence of these interventions: governance empowerment facilitates curriculum transformation, which in turn underpins the structural reforms needed for systemic decolonisation.

This model places Indigenous self-determination at the heart of educational reform, challenging institutions to move beyond rhetorical inclusion towards structural changes that redistribute power and realign educational priorities. The following are actionable recommendations for all stakeholders.

\noindent\textbf{i). Embed Indigenous Co-Governance in ICT Curriculum Decision-Making}\\
Indigenous participation in ICT education must extend beyond advisory roles to positions of shared governance and decision-making authority. Institutions should establish formal co-governance structures at the faculty and school levels, ensuring Indigenous communities and leaders have direct influence over curriculum design, educational goals, and assessment frameworks. Such mechanisms must move beyond tokenistic representation to enable Indigenous epistemologies and community priorities to shape the core of ICT education.

\noindent\textbf{ii). Reframe Employability and Innovation through Community-Defined Goals}\\
Current curriculum reforms often prioritise employability and innovation framed by market needs. To counteract this, institutions must collaborate with Indigenous stakeholders to redefine these objectives in ways that reflect community-defined aspirations, such as digital sovereignty, cultural revitalisation, and local economic empowerment. Employability metrics should include community impact indicators, not just industry-aligned outcomes.

\noindent\textbf{iii). Institutionalise Cultural Safety and Reflexive Pedagogies}\\
Cultural safety training should be institutionalised as a mandatory component for both students and educators within ICT programs. Beyond awareness, pedagogical practices must encourage critical reflexivity among non-Indigenous students and staff, enabling them to confront systemic inequities and colonial legacies in technology development and use. This approach aligns with critical pedagogy’s emphasis on dialogue, power consciousness, and social justice.

\noindent\textbf{iv). Develop Targeted Pathways for Indigenous Participation in ICT Careers}\\
Given the stark underrepresentation of Indigenous Australians in ICT professions, targeted programs are necessary to establish clear pathways into technical, academic, and entrepreneurial roles. Initiatives may include scholarship programs, mentorship networks with Indigenous ICT professionals and entrepreneurs, and partnerships with Indigenous-led organisations to create internship and employment opportunities.

\noindent\textbf{v). Promote Sector-Wide Accountability and Transparent Reporting}\\
Universities and policy bodies must commit to transparent, discipline-specific reporting on Indigenous participation and outcomes within ICT faculties. Aggregated, institution-wide data often obscures the persistent underrepresentation at the school level. A sector-wide framework for accountability, tracking enrolment, retention, graduate outcomes, and governance participation in ICT disciplines, is essential to measure progress and identify systemic gaps.

\noindent\textbf{vi). Resist Commodification of Indigenous Knowledge in Digital Spaces}\\
In response to the increasing commodification of Indigenous cultural content within global digital markets, ICT curricula should critically interrogate the ethics of knowledge production and ownership \cite{nanduri2024exploring}. Indigenous data sovereignty principles must be integrated into teaching, ensuring students understand the socio-political dynamics of technology and the importance of protecting Indigenous intellectual property and cultural expressions from exploitation.

\noindent\textbf{vii). Foster Hybrid Economic and Epistemic Models in ICT Education}\\
Finally, ICT education should embrace hybrid models that sustain Indigenous cultural, social, and economic practices alongside technical competencies. Programs must resist homogenisation pressures by embedding localised content, community-based projects, and place-based pedagogies that value Indigenous ways of knowing and doing. This approach supports a transformative vision of ICT education that challenges neoliberal economic logics and fosters genuine Indigenous self-determination.

Collectively, these recommendations offer a pathway for moving beyond superficial inclusion strategies towards a structurally decolonised ICT education landscape. They emphasise the need for systemic change in governance, pedagogy, and policy frameworks to ensure that Indigenous communities are not merely included but empowered as equal partners in defining the future of computing education.

\section{Conclusion}
\label{sec:conclusion}
This paper has examined the decolonisation of Australian ICT education through the dual lenses of Critical Political Economy and critical pedagogy, offering a holistic framework to dismantle entrenched colonial and neoliberal structures. We demonstrated how these forces have perpetuated social exclusion and the severe underrepresentation of First Peoples in ICT, visualising this dynamic through our ``exclusion triangle.'' Our analysis of Indigenous participation in ICT education further exposed the digital divide’s roots in systemic bias and racism.

Given ICT’s critical importance to First Nations communities, decolonising its pedagogy is essential for fostering genuine engagement and empowerment. Positioned at the apex of the exclusion triangle, decolonised ICT education serves as the catalyst for breaking this cycle, reframing learning around equity, justice, and relationality. We articulated four CRED strategies (Challenge, Reframe, Empower, and Disrupt) and validated them through handbook analyses, Indigenous engagement and recruitment studies, and case work with First Nations tech entrepreneurs.

A readiness survey of current ICT students revealed a promising yet nuanced landscape: while many students support curriculum transformation and identify clear avenues for innovation, they also highlighted significant institutional and attitudinal barriers. From a CPE standpoint, these obstacles stem from inequitable resource distribution and the privileging of Eurocentric curricula that marginalise Indigenous knowledge systems. By harnessing student willingness and centring Indigenous pedagogies, institutions can overcome these barriers, but only through sustained commitment to developing resources and enacting systemic change that guarantees authentic, inclusive integration.

Indigenous leadership is pivotal in driving the shift from mere representation to the systemic inclusion of First Peoples within ICT education. This transformative process requires overcoming entrenched political biases and centring Indigenous knowledges at the heart of institutional practices. A CPE perspective provides a robust framework for guiding interventions across governance, community leadership, curriculum design, pedagogical practices, policy development, and sector accountability. In light of these insights, we have proposed a set of actionable recommendations for all stakeholders to support a structurally decolonised ICT education landscape.

Future research could prioritise the following areas:
\begin{itemize}
    \item Implementation Studies: Explore how proposed reforms can be effectively introduced in diverse educational settings.
    \item Impact Assessment: Conduct longitudinal studies to evaluate the effects of decolonised curricula on student outcomes, particularly for Indigenous learners.
    \item Scalability Research: Investigate how these reforms can be adapted or expanded to other STEM disciplines and regions, both within Australia and beyond.
\end{itemize}

\begin{acks}

We pay our respects to Aboriginal and Torres Strait Islander Elders past and present and acknowledge the enduring knowledge systems, cultures, and contributions of First Peoples communities that have informed this work.

We sincerely thank the Indigenous scholars, professionals, entrepreneurs, and students who generously shared their perspectives and insights throughout this project. We are particularly grateful to Distinguished Professor Mark Rose, Professor Tyson Yunkaporta, Professor Gabrielle Fletcher, A/Professor Al. Fricker and Ms Joleen Ryan at Deakin University, Ms Sarah Watts, Ms Cody Blundstone, Ms Kerris McLiver, Ms Mikaela Jade at Indigital, Mr Jack Reis at Baidam Solutions, and Ms Brooke Lee Williams at NIKERI Institute for their valuable guidance and support.

We also thank Professor Nicole Herbert (University of Tasmania) Associate Professor Rosetta Romano (University of Canberra) and Associate Professor Angela Ziebell (Deakin University) for their insights into STEM curriculum Indigenisation and their constructive contributions to the development of this work.

Any errors or omissions remain the responsibility of the authors.

\end{acks}

\bibliographystyle{elsarticle-num}
\bibliography{cpe}

\end{document}